\documentclass[showpacs,floatfix,superscriptaddress]{revtex4}
\usepackage{graphicx}
\usepackage{epsfig}
\usepackage{bm}
\usepackage[utf8]{inputenc}
\usepackage{amssymb}
\usepackage{float}
\usepackage{placeins}
\usepackage{amsmath}
\usepackage{dcolumn}
\usepackage{latexsym}
\usepackage{subfig}
\usepackage{amsthm}
\usepackage{framed}
\usepackage{cancel}
\usepackage{mathtools}

\usepackage[colorlinks]{hyperref}
\usepackage[dvipsnames]{xcolor}
\definecolor{Qone}{RGB}{125,38,55}
\definecolor{Qtwo}{RGB}{185,105,90}
\definecolor{Qthree}{RGB}{220,190,145}
\definecolor{Qfour}{RGB}{185,210,200}
\definecolor{Qfive}{RGB}{95,165,205}

\hypersetup{
     breaklinks=true,
    pdfstartview={FitH},    
    colorlinks=true,       
    linkcolor=blue,          
    citecolor=red,        
    filecolor=magenta,      
    urlcolor=blue,           
    anchorcolor=green,      
    linktocpage=true
}

\def\doi{http://doi.org}

\begin{document}

\title{Probing f(R) gravity via EHT Observations of M87* and Sgr A*  }

\author{Elham Arabahmadi}
\email[]{elham.arabahmadi@umail.umz.ac.ir, elhaam.arabahmadi@gmail.com}
\affiliation{Department of Theoretical Physics, Faculty of Sciences, University of Mazandaran,\\
47416-95447, Babolsar, Iran}

\author{Sara Saghafi}
\email[]{saghafisara1366@gmail.com}
\affiliation{Department of Theoretical Physics, Faculty of Sciences, University of Mazandaran,\\
47416-95447, Babolsar, Iran}
\affiliation{School of Physics, Damghan University, Damghan.\\
 3671645667, Iran}

\author{Kourosh Nozari}
\email[]{nozari7450@gmail.com, knozari@umz.ac.ir (Corresponding Author) }
\affiliation{Department of Theoretical Physics, Faculty of Sciences, University of Mazandaran,\\
47416-95447, Babolsar, Iran}

\begin{abstract}
We study the optical properties of charged constant-curvature black holes in six four-dimensional metric $F(R)=R+f(R)$ gravity models: quadratic, Appleby--Battye, Starobinsky late-time, Hu--Sawicki, Tsujikawa, and Linder exponential gravity. For each model we select a locally stable constant-curvature branch and determine $F'(R_0)$, which rescales the Maxwell charge as $Q_{\rm eff}^2=Q^2/F'(R_0)$. This exposes an optical degeneracy: different actions can yield the same observables for the same effective pair $\{R_0,F'(R_0)\}$. We derive null geodesics, effective potentials, photon spheres, and finite-distance shadow radii and compare the predictions with EHT-inferred shadow sizes for M87$^*$ and Sgr~A$^*$. Shadows are circular and shrink as charge increases. All six benchmark models satisfy the adopted M87$^*$ and VLTI intervals over the charge grid, whereas the Keck interval excludes the benchmark Starobinsky late-time and Tsujikawa branches at $Q/M=0.8$. Scans over locally stable branches yield charge-dependent parameter bounds, with Keck typically providing the tightest lower-shadow constraints. We discuss the assumptions under which these geometric bounds can be interpreted as tests of constant-curvature $F(R)$ gravity.

Keywords: Black Hole Shadow, $f(R)$ Gravity, Event Horizon Telescope, M87*, Sgr A*.
\end{abstract}

\maketitle

\section{Introduction}
\label{sec:introduction}

General Relativity (GR) has passed precision tests ranging from Solar-System observations to the dynamics of compact binary systems. Despite these successes, the nature of dark matter, the origin of cosmic acceleration, and the possible role of high-curvature corrections continue to motivate extensions of the Einstein--Hilbert framework
\cite{SotiriouFaraoni:2010,DeFeliceTsujikawa:2010,
CliftonFerreiraPadillaSkordis:2012,NojiriOdintsov:2011,
CapozzielloFrancaviglia:2008,CognolaEtAl:2006,
CapozzielloCardoneTroisi:2007,CruzDombrizDobado:2006}.
Among these extensions, metric $f(R)$ gravity offers a direct generalization of the gravitational action through the replacement $R\rightarrow F(R)=R+f(R)$. The resulting additional scalar degree of freedom allows gravitational dynamics to depart from GR, while suitable choices of $F(R)$ can admit stable backgrounds and recover a GR-like regime where observational constraints are stringent
\cite{Starobinsky:2007hu,HuSawicki:2007,Tsujikawa:2007xu,Linder:2009jz,
Frolov:2008uf,CognolaEtAl:2008}.
This framework has consequently been explored as a gravitational description of early- and late-time accelerated expansion
\cite{Nojiri:2006ri,NojiriOdintsov:2003PRD,NojiriOdintsov:2003PLB,
NojiriOdintsov:2004PLB,NojiriOdintsov:2004GRG,NojiriOdintsov:2005PLB,
NojiriOdintsov:2008PRD,NojiriOdintsov:2008PLB,
AmendolaCapozzielloLitterioOcchionero:1992,CapozzielloCarloniTroisi:2003,
CapozzielloCardoneTroisi:2005,CapozzielloNojiriOdintsov:2006,
AmendolaTsujikawa:2010book}.
The existence of several theoretically motivated functions raises a corresponding observational question: which gravitational measurements can distinguish their predictions?

Black holes provide a natural setting for addressing this question beyond the cosmological and weak-field regimes. Their strong gravitational fields allow modifications of the spacetime geometry to be investigated through horizon structure, particle motion, and photon propagation. Static, spherically symmetric black-hole solutions in $f(R)$ gravity have been studied extensively in connection with their stability, thermodynamics, and observable properties
\cite{MultamakiVilja2006,CruzDombriz2009,CembranosCruzDombrizJimeno:2014,
Hendi:2010Maxwell,SebastianiZerbini2011,HendiMomeni:2011,
HendiPanahMousavi:2012,CanateJaimeSalgado:2016,
SoroushfarSaffariKamvar:2016,CognolaEtAl:2005}.
Within this setting, constant-curvature branches provide an explicit connection between the gravitational action and the black-hole metric. For a Maxwell source in four dimensions, the electromagnetic energy-momentum tensor is traceless, and the curvature therefore satisfies the same algebraic condition as in vacuum,
$R_0F'(R_0)-2F(R_0)=0$.
The charged geometry nevertheless retains a dependence on the action through the electromagnetic term, which is rescaled by $1/F'(R_0)$. Thus, the solution takes a Reissner--Nordstr\"om--(anti-)de Sitter form with effective metric charge
$Q_{\mathrm{eff}}^2=Q^2/F'(R_0)$,
where $Q$ is the conserved Maxwell charge. Different actions can consequently modify the geometry through different constant-curvature branches and charge-rescaling factors.

These geometric differences can be examined through the motion of photons. In a static, spherically symmetric spacetime, unstable circular null orbits determine the photon sphere and the critical impact parameter associated with the geometric shadow
\cite{Synge1966,Bardeen1973,Chandrasekhar1983,
Falcke:2000,HiokiMaeda2009,ClaudelVirbhadraEllis:2001,
CveticGibbonsPope:2016,CunhaHerdeiro:2018,PerlickTsupko:2022}.
Spherical symmetry fixes the shadow to be circular, leaving its radius as the principal shadow observable sensitive to the metric. Previous investigations of photon motion and shadows in $f(R)$ gravity have explored this connection between modified geometries and optical signatures
\cite{DastanSaffariSoroushfar:2022}.
Related studies of charged black holes in Einstein--Horndeski--Maxwell gravity have examined shadow-size comparisons and light deflection
\cite{NozariSaghafi:2023ehm},
while other nonstandard black-hole backgrounds provide further examples of optical probes of gravitational physics
\cite{PunKovacsHarko:2008,SoroushfarUpadhyay:2020}.
These studies motivate a systematic comparison of explicit gravitational models, with particular attention to whether differences in their actions lead to distinguishable photon observables.

The Event Horizon Telescope (EHT) images of M87$^*$ and Sgr~A$^*$ give such comparisons an observational basis
\cite{EHTM87_I_2019,EHTM87_VI_2019,EHTSgrA_I_2022,EHTSgrA_VI_2022}.
The inferred shadow sizes can be used to assess departures from the GR prediction, provided that the relationship between the observed emission ring and the ideal photon-capture shadow is treated carefully. This relationship depends on the emitting environment and the assumptions entering the observational calibration; the resulting intervals therefore serve as phenomenological constraints on the underlying geometry
\cite{GrallaHolzWald:2019,KocherlakotaEtAl:2021,VagnozziEtAl:2023,
JohannsenPsaltis:2010,BroderickJohannsenLoebPsaltis:2014,PsaltisEtAl:2020,
MizunoEtAl:2018}.
For constant-curvature $F(R)$ black holes, applying these intervals requires more than calculating a shadow for each action separately. The admissible curvature branch must be identified, its local stability and horizon structure must be checked, and the combinations of parameters actually measured by the shadow must be distinguished from the parameters of the action.

The present work brings these requirements together in a comparative analysis of six models: quadratic gravity, the $R^2$-corrected Appleby--Battye model, the Starobinsky late-time model, Hu--Sawicki gravity, Tsujikawa gravity, and Linder exponential gravity. The specific contribution is a common treatment that connects locally stable constant-curvature branches to their optical predictions and charge-dependent EHT-compatible parameter regions. For each model, we determine $R_0$ and $F'(R_0)$, impose the relevant black-hole and photon-sphere admissibility conditions, and calculate the null effective potential, photon-sphere radius, and shadow size. We organize the comparison through the dimensionless quantities
$\epsilon=Q^2/[F'(R_0)M^2]$ and $\xi=R_0M^2$,
which separate the shared optical geometry from the model-dependent mapping of action parameters. This approach explains both the near coincidence of some benchmark predictions and the stronger parameter sensitivity of others at larger assumed charge. It also identifies when apparently different gravitational models yield exactly the same metric and hence the same photon observables.

To connect this comparison consistently with the adopted EHT intervals, we first define the shadow for a static observer at finite distance, since nonzero constant curvature generally precludes asymptotic flatness. The numerical analysis then uses a local quasi-asymptotically flat approximation in which curvature corrections at the photon sphere and observer are neglected; finite-distance curvature effects are retained in the general expression but are not explored numerically. In this approximation, the shadow radius depends on the single combination $\epsilon$, so the Maxwell charge and $F'(R_0)$ cannot be inferred separately from shadow size alone. The resulting restrictions on the six models are therefore conditional on the assumed charge and observer approximation. By comparing fixed benchmark branches and scanning their admissible parameter domains against the M87$^*$ and Sgr~A$^*$ intervals, we quantify these restrictions while establishing the associated limits on distinguishing constant-curvature $F(R)$ theories through black-hole shadows.

\section{$f(R)$ Gravity}
\label{sec:fR_gravity}

In metric $f(R)$ gravity the full gravitational function is written as $F(R)=R+f(R)$, where $f(R)$ denotes the correction to the Einstein--Hilbert Lagrangian
\cite{Buchdahl:1970,BarrowOttewill:1983,SotiriouFaraoni:2010,
DeFeliceTsujikawa:2010,CapozzielloDeLaurentis:2011,Sotiriou:2006CQG}. The general theory contains a scalar degree of freedom, often called the
scalaron; its scalar--tensor description and phenomenology have been discussed
extensively \cite{CapozzielloDeFelice:2008,NojiriOdintsov:2007PLB}. Phenomenologically viable models should recover the well-tested GR regime in suitable limits while avoiding gravitational and curvature instabilities. Our analysis concerns charged black-hole solutions on constant-curvature branches rather than the complete cosmological evolution of these models.

For a selected curvature $R=R_0$, positivity of the effective gravitational coupling requires
\begin{equation}
F'(R_0)>0,\qquad G_{\rm eff}=\frac{G}{F'(R_0)}.
\end{equation}
The usual metric $f(R)$ stability conditions also require $F''(R_0)>0$ in the non-degenerate scalar sector, while the scalaron mass squared is \cite{DolgovKawasaki:2003,Starobinsky:2007hu,
DeFeliceTsujikawa:2010,Tsujikawa:2007PRD,
TsujikawaUddinTavakol:2008}
\begin{equation}
 m_s^2=\frac{F'(R_0)-R_0F''(R_0)}{3F''(R_0)}.
 \label{eq:scalaron_mass_general}
\end{equation}
Consequently, for $F''(R_0)>0$ the non-tachyonic condition is
\begin{equation}
F'(R_0)-R_0F''(R_0)>0.
\label{eq:scalaron_stability_general}
\end{equation}
These criteria are applied to the specific branches listed in Sec.~\ref{sec:models}. They test local linearized stability and do not, by themselves, establish full cosmological or Solar-System viability.

Cosmological consistency, weak-field behavior, and an acceptable structure-formation history further constrain the allowed parameter spaces of particular functions \cite{AmendolaGannoujiPolarskiTsujikawa:2007,SongHuSawicki:2007,
SawickiHu:2007,AmendolaPolarskiTsujikawa:2007PRL,
AmendolaPolarskiTsujikawa:2007IJMPD,
CapozzielloNojiriOdintsovTroisi:2006,AmendolaTsujikawa:2008}.
Solar-System and post-Newtonian requirements, as well as the behavior of the
additional scalar degree of freedom in dense environments, provide further
constraints \cite{NavarroVanAcoleyen:2007,Olmo:2005PRL,Olmo:2007PRD,
ErickcekSmithKamionkowski:2006,SaffariRahvar:2008,
ChibaSmithErickcek:2007,KobayashiMaeda:2008,BabichevLanglois:2009}.
The literature-motivated model parameters below are benchmark domains, not joint cosmological posteriors; only the selected constant-curvature branches and their optical predictions are assessed here.

\section{Metric and Field Equations}
\label{Metric}

In order to investigate the optical properties of charged black holes in
$f(R)$ gravity, we consider the four-dimensional $f(R)$-Maxwell action
\begin{equation}
S = \frac{1}{16\pi G}\int d^4x\,\sqrt{-g}\,
\left[ R+f(R)-F_{\mu\nu}F^{\mu\nu}\right],
\label{action_fR_Maxwell}
\end{equation}
where $f(R)$ denotes the deviation from the Einstein--Hilbert term and
$F_{\mu\nu}$ is the electromagnetic field tensor. It is convenient to
introduce the full gravitational function
\begin{equation}
F(R)\equiv R+f(R),
\end{equation}
so that $F'(R)=1+f'(R)$. Varying the action with respect to the metric gives
the $f(R)$-Maxwell field equations
\cite{SotiriouFaraoni:2010,DeFeliceTsujikawa:2010,CruzDombriz2009}
\begin{equation}
\bigl(1+f'(R)\bigr)R_{\mu\nu}
-\frac{1}{2}g_{\mu\nu}\bigl[R+f(R)\bigr]
+\bigl(g_{\mu\nu}\Box-\nabla_\mu\nabla_\nu\bigr)f'(R)
-2F_{\mu\rho}F_{\nu}{}^{\rho}
+\frac{1}{2}g_{\mu\nu}F_{\rho\sigma}F^{\rho\sigma}
=0 .
\label{field_eq_fR_Maxwell}
\end{equation}
Here a prime denotes differentiation with respect to $R$, and $\Box\equiv\nabla_\alpha\nabla^\alpha$. The last two terms represent the electromagnetic contribution arising directly from the Maxwell sector of the action. The derivative terms involving $f'(R)$ encode the additional scalar degree of freedom of $f(R)$ gravity and are responsible for deviations from General Relativity.

It is important to distinguish between the vacuum constant curvature and the charged constant curvature sectors. In the absence of matter, and for
a constant scalar curvature $R=R_0$, the derivative terms in
Eq.~\eqref{field_eq_fR_Maxwell} vanish, and the field equations reduce to
\begin{equation}
R_{\mu\nu}
=
\frac{R_0+f(R_0)}
{2\bigl(1+f'(R_0)\bigr)}
\,g_{\mu\nu}.
\label{vacuum_constant_curvature_relation}
\end{equation}
This relation is a vacuum result and should not be interpreted as the full
tensorial equation for a charged black hole. In the charged case, the
electromagnetic energy-momentum tensor is nonzero. However, in four
dimensions the Maxwell energy-momentum tensor is traceless,
$T^{(EM)\,\mu}_{\ \ \ \ \mu}=0$. Therefore, taking the trace of
Eq.~\eqref{field_eq_fR_Maxwell} gives the same algebraic
constant curvature condition as in the vacuum case,
\begin{equation}
2\bigl(1+f'(R_0)\bigr)R_0
-4\bigl[R_0+f(R_0)\bigr]=0 ,
\label{trace_condition_4D}
\end{equation}
or equivalently
\begin{equation}
R_0=\frac{2f(R_0)}{f'(R_0)-1}.
\label{R0_condition_4D}
\end{equation}
Thus, while the trace equation determining the admissible constant curvature branches is not modified by the Maxwell field in four dimensions, the full metric solution is affected by the electromagnetic source.

The electromagnetic field satisfies the source-free Maxwell equation
\begin{equation}
\nabla_{\mu}F^{\mu\nu}=0 .
\label{eq:maxwell_equation}
\end{equation}
For a static and spherically symmetric electric field, we take
\begin{equation}
\mathcal{A}_{\mu}=(V(r),0,0,0).
\end{equation}
The $\nu=t$ component of Eq.~\eqref{eq:maxwell_equation} then gives
\begin{equation}
\partial_r\!\left(r^2 F^{rt}\right)=0,
\end{equation}
so that
\begin{equation}
V(r)=\frac{Q}{r},
\qquad
F_{tr}=\frac{Q}{r^2},
\label{eq:maxwell_field}
\end{equation}
up to an irrelevant additive gauge constant in $V(r)$.

Here $Q$ denotes the conserved geometrized Maxwell charge, normalized by the electric flux through a two-sphere,
\begin{equation}
Q=\frac{1}{4\pi}\int_{S^2} {}^{\star}F .
\label{eq:maxwell_charge_flux}
\end{equation}
Thus, $Q$ is fixed by the Maxwell field itself and is distinguished from the effective charge parameter that appears in the spacetime geometry.

We now consider the static and spherically symmetric line element
\cite{CruzDombriz2009,PerezBergliaffaNunes:2011}
\begin{equation}
ds^2=e^{-2\Phi(r)}A(r)\,dt^2
-A^{-1}(r)\,dr^2-r^2d\Omega^2 ,
\label{static_spherical_metric}
\end{equation}
where $A(r)$ is the radial metric function and $\Phi(r)$ represents a
possible anomalous redshift. In what follows, we restrict ourselves to the
constant-redshift branch and set $\Phi(r)=0$. This choice gives the standard
form
\begin{equation}
ds^2=A(r)dt^2-A^{-1}(r)dr^2-r^2d\Omega^2 .
\end{equation}

For constant scalar curvature, the vacuum radial equation takes the form
\begin{equation}
A''(r)+\frac{2}{r}A'(r)
=
-\frac{R_0}{2}.
\label{radial_eq_constant_curvature}
\end{equation}
Its vacuum solution contains the Schwarzschild--(anti-)de Sitter structure.
The charged solution, however, must be obtained from the full
$f(R)$-Maxwell system.
For constant scalar curvature $R=R_0$, the derivative terms in the gravitational field equations vanish. Using the constant curvature condition together with the traceless Maxwell stress tensor, the field equations may be written as
\begin{equation}
R_{\mu\nu}
=
\frac{R_0}{4}g_{\mu\nu}
+
\frac{2}{F'(R_0)}
\left(
F_{\mu\rho}F_{\nu}{}^{\rho}
-\frac{1}{4}g_{\mu\nu}
F_{\rho\sigma}F^{\rho\sigma}
\right).
\label{eq:constant_curvature_maxwell}
\end{equation}
Therefore, for the conserved Maxwell charge defined in Eq.~\eqref{eq:maxwell_charge_flux}, the electromagnetic contribution to the geometry is rescaled by $1/F'(R_0)$. The resulting static charged solution is
\begin{equation}
A(r)
=
1-\frac{2GM}{r}
+\frac{Q^2}{\bigl(1+f'(R_0)\bigr)r^2}
-\frac{R_0}{12}r^2 .
\label{metric}
\end{equation}
Equivalently, in terms of the full function $F(R)$, the charge term is rescaled by $\frac{1}{F'(R_0)}=\frac{1}{1+f'(R_0)}$.
Therefore, for later convenience we define
\begin{equation}
Q_{\rm eff}^2\equiv \frac{Q^2}{F'(R_0)}
=\frac{Q^2}{\bigl(1+f'(R_0)\bigr)} ,
\label{eq:mq_shadow}
\end{equation}
so that, in geometrized units $G=c=1$, the metric function can be written as
\begin{equation}
A(r)=1-\frac{2M}{r}
+\frac{Q_{\rm eff}^2}{r^2}
-\frac{R_0}{12}r^2 .
\label{metric_q}
\end{equation}

Here $M$ denotes the mass parameter associated with the $1/r$ term of the metric, while $Q$ is the conserved geometrized Maxwell charge defined by the flux in Eq.~\eqref{eq:maxwell_charge_flux}. After setting $G=c=1$, $M$ therefore denotes the corresponding geometrized gravitational mass scale. The effective metric charge is $Q_{\rm eff}^2=Q^2/F'(R_0)$; hence $Q_{\rm eff}$ is not an independent electromagnetic charge, but rather the gravitationally rescaled charge associated with the selected constant curvature $F(R)$ branch.

In comparing with EHT shadow-size constraints, we normalize all radial quantities by this same geometrized mass scale $M$. The dynamical mass-to-distance measurements entering the EHT analysis constrain the gravitational mass scale governing the orbital potential. Provided that scalaron-mediated corrections are negligible on the scales relevant to the dynamical mass determination, the metric mass parameter can be identified with the corresponding EHT gravitational mass scale. Accordingly, no additional factor of $F'(R_0)$ is introduced in the dimensionless ratios $R_{\rm sh}/M$ and $Q/M$ used below.

The constant curvature $R_0$ plays the role of an effective cosmological constant. In four dimensions one may identify $R_0=4\Lambda_{\rm eff}$; hence $R_0>0$ corresponds to a de Sitter-type branch, while $R_0<0$ corresponds to an anti-de Sitter-type branch. For the fiducial branches used in the present work, the quadratic model gives $R_0=0$, whereas the remaining selected branches have $R_0>0$. In the limit $f(R)\rightarrow0$ and $R_0\rightarrow0$, Eq.~\eqref{metric} reduces to the standard Reissner--Nordstr\"om solution of General Relativity.

The static spherical geometry makes the shadow circular; its radius depends on $R_0$ and the rescaled Maxwell charge $Q_{\rm eff}^2$, as analyzed below.


\section{Selected $f(R)$ Models}
\label{sec:models}

In this section, we specify the representative $f(R)$ models used in the numerical analysis. As introduced in the previous section, we write the full gravitational function as
\begin{equation}
F(R)=R+f(R),
\end{equation}
where $f(R)$ denotes the deviation from the Einstein--Hilbert term. The viability conditions are therefore expressed in terms of the full function $F(R)$. In particular, $F'(R)>0$ ensures a positive effective gravitational coupling, while $F''(R)>0$, when applicable, is associated with the stability of the scalar degree of freedom. We focus on representative models that admit phenomenologically acceptable parameter domains and, where applicable, recover a GR-like regime at high curvature.\cite{SotiriouFaraoni:2010,DeFeliceTsujikawa:2010}.

We therefore report both $R_0$ and $F'(R_0)$ for each branch, which together fix the charged metric.


\subsection{constant curvature Condition}
\label{subsec:R0_condition}

For a constant curvature branch,
\begin{equation}
R=R_0=\mathrm{const},
\end{equation}
the derivative terms in the $f(R)$ field equations vanish. In vacuum, the trace equation in $D$ dimensions reduces to \cite{CruzDombriz2009,SotiriouFaraoni:2010,DeFeliceTsujikawa:2010}
\begin{equation}
2F'(R_0)R_0-D F(R_0)=0 .
\label{eq:trace_constR}
\end{equation}
Equivalently, using $F(R)=R+f(R)$, this relation can be written as
\begin{equation}
R_0=
\frac{D f(R_0)}
{2\bigl(1+f'(R_0)\bigr)-D}.
\label{eq:R0_general}
\end{equation}
For the four-dimensional charged $f(R)$-Maxwell solution used in this work, the Maxwell energy-momentum tensor is traceless. Hence, the same algebraic condition determines the admissible constant curvature branches, although the full tensorial field equations are modified by the electromagnetic source. In what follows, we set $D=4$ and retain only branches satisfying
\begin{equation}
F'(R_0)>0 .
\end{equation}

\subsection{Benchmark Models}
\label{subsec:benchmark_models}

Before introducing the individual benchmark models, we clarify the logic behind the parameter choices used in this work. The adopted values are not intended to represent full cosmological posterior intervals. Rather, they are chosen as representative benchmark points or ranges within phenomenologically viable branches of the corresponding $F(R)$ models. The selection is guided by several requirements: each model must admit a real constant-curvature solution of Eq.~\eqref{eq:R0_general}; the selected branch must satisfy $F'(R_0)>0$, $F''(R_0)>0$, and $m_s^2>0$; and the resulting charged geometry must possess a real photon sphere located in the static region of the spacetime. These requirements are consistent with the standard viability conditions of metric $F(R)$ gravity ~\cite{SotiriouFaraoni:2010,DeFeliceTsujikawa:2010,HuSawicki:2007,Starobinsky:2007hu,Tsujikawa:2007xu,Linder:2009jz,PerezRomero:2017}.

These are literature-motivated benchmark domains, with EHT measurements acting as an additional strong-field filter rather than replacing cosmological constraints.

\paragraph*{\textbf{Model A: Starobinsky Quadratic Model.}}
This model corresponds to the original Starobinsky $R^2$ inflationary model, which represents one of the earliest and simplest higher-curvature modifications of General Relativity~\cite{Starobinsky:1980te}. The simplest higher-curvature extension of GR is
\begin{equation}
F(R)=R+\alpha R^2,
\label{eq:quadratic}
\end{equation}
where $\alpha$ has dimensions of $[R]^{-1}$. This model introduces the scalaron degree of freedom, with an effective mass scale controlled by $\alpha$. In cosmological applications, the same correction can drive curvature-induced inflation. The resulting inflationary scenario is in very good agreement with current cosmological observations, but predicts only a small primordial tensor contribution, usually expressed in terms of a small tensor-to-scalar ratio \cite{Planck:2018jri,ACT:2024mss}. The stability condition requires $\alpha>0$, equivalently $F''(R)=2\alpha>0$~\cite{SotiriouFaraoni:2010,DeFeliceTsujikawa:2010}.

For the constant curvature branch considered here, the parameter $\alpha$ fixes the strength of the quadratic correction but does not generate an additional optical deformation. Indeed, in four dimensions, Eq.~\eqref{eq:R0_general} gives
\begin{equation}
R_0=0 .
\end{equation}
Moreover,
\begin{equation}
F'(R_0)=1 .
\end{equation}
Since $F''(R_0)=2\alpha$ and $R_0=0$, the scalaron mass is
\begin{equation}
m_s^2=\frac{1}{6\alpha}>0 ,
\end{equation}
for the adopted stable sector $\alpha>0$.
Thus, the effective charge factor reduces to $Q^2_{\rm eff}=Q^2$. Therefore, in the constant curvature sector considered in this work, the quadratic model provides the Reissner--Nordstr\"om reference branch rather than an independent optical deformation.
\\

\paragraph*{\textbf{Model B: $R^2$-Corrected Appleby--Battye Model.}}
The Appleby--Battye model provides a viable late-time modification of gravity
without introducing a bare cosmological constant \cite{ApplebyBattye:2008}. We consider its $R^2$-corrected form
\begin{equation}
F(R)=
\frac{R}{2}
+\frac{\epsilon_{B}}{2}
\ln\!\left[
\frac{\cosh(R/\epsilon_{B}-b)}
{\cosh b}
\right]
+\frac{R^2}{6\mathcal{M}^2},
\label{eq:appleby_battye}
\end{equation}
for which $F(0)=0$.

We adopt the representative values
\begin{equation}
b=2.18,
\qquad
\frac{\epsilon_{B}}{\mathcal{M}^2}=10^{-7}.
\end{equation}
Defining $x=R_0/\epsilon_{B}$, the constant curvature condition admits a
stable positive-curvature branch
\begin{equation}
\frac{R_0}{\epsilon_{B}}\simeq4.296901714 .
\end{equation}
For this branch,
\begin{equation}
F'(R_0)\simeq0.985710161 .
\end{equation}
Moreover,
\begin{equation}
\epsilon_{B} F''(R_0)\simeq0.028171592>0,
\qquad
\frac{m_s^2}{\epsilon_{B}}\simeq10.230869>0 .
\end{equation}
The smaller positive-curvature solution is discarded because it is unstable.
\\


\paragraph*{\textbf{Model C: Starobinsky Late-Time Dark-Energy Model.}}
The Starobinsky late-time dark-energy model is defined as~\cite{Starobinsky:2007hu,SotiriouFaraoni:2010,DeFeliceTsujikawa:2010}
\begin{equation}
F(R)=R+\lambda R_s\left[\left(1+\frac{R^2}{R_s^2}\right)^{-n}-1\right],
\qquad \lambda>0,\; n>0 .
\label{eq:starobinsky2007}
\end{equation}
At high curvature, $R\gg R_s$, the correction approaches a constant and the model tends to a GR-like regime with an effective cosmological constant. Around $R\sim R_s$, the modification becomes relevant and can support late-time positive accelerated expansion.
In the present work, we adopt $n=2$ and $\lambda=1$, as a representative viable benchmark. Solving the constant curvature condition gives the stable positive-curvature branch
\begin{equation}
\frac{R_0}{R_s}\simeq1.637398540 .
\end{equation}
For this branch,
\begin{equation}
F'(R_0)\simeq0.868692131 .
\end{equation}
The stability conditions are also satisfied,
\begin{equation}
R_sF''(R_0)\simeq0.270253624>0,
\qquad
\frac{m_s^2}{R_s}\simeq0.525653439>0 .
\end{equation}
The additional positive curvature branch at $R_0/R_s=1$ is discarded because it is unstable.
\\


\paragraph*{\textbf{Model D: Hu--Sawicki Gravity.}}
The Hu--Sawicki model is one of the most widely used viable $F(R)$ constructions and is given by~\cite{HuSawicki:2007}
\begin{equation}
F(R)=R-m_{\rm HS}^2\,
\frac{c_1\left(R/m_{\rm HS}^2\right)^n}
{c_2\left(R/m_{\rm HS}^2\right)^n+1}.
\label{eq:husawicki}
\end{equation}
In the high-curvature regime, $R\gg m^2_{\rm HS}$, the modification approaches a constant, so the model closely mimics GR with an effective cosmological constant. 
It has been extensively studied in cosmological phenomenology, including background evolution, the growth of structure, weak-lensing observables, and Solar-System viability, and its parameter space has been constrained using both current and forecast observational data
\cite{SotiriouFaraoni:2010,DeFeliceTsujikawa:2010,
YanEtAl:2026,MartinelliEtAl:2012,
HuRaveriRizzatoSilvestri:2016,Nozari:2009phantom}.

For the present benchmark we set $n=1$ and adopt the conventional cosmological Hu--Sawicki deviation parameter
\begin{equation}
|f_{R0}^{\rm cos}|=10^{-5.32}.
\end{equation}
This quantity refers to the present cosmological background and should not be confused with the derivative evaluated on the black hole constant curvature branch $R_0$ considered below.
Using the corresponding native Hu--Sawicki parameterization gives approximately
\begin{equation}
c_1\simeq4.1896\times10^{4},
\qquad
c_2\simeq3.2558\times10^{3}.
\end{equation}
The selected positive constant curvature branch is
\begin{equation}
\frac{R_0}{m_{\rm HS}^2}\simeq25.73538834 ,
\end{equation}
for which
\begin{equation}
F'(R_0)\simeq0.999994033 .
\end{equation}
In addition,
\begin{equation}
m_{\rm HS}^2F''(R_0)
\simeq4.63735\times10^{-7}>0,
\qquad
\frac{m_s^2}{m_{\rm HS}^2}
\simeq7.18788\times10^{5}>0 .
\end{equation}
\\


\paragraph*{\textbf{Model E: Tsujikawa Gravity.}}
The Tsujikawa model is described by the hyperbolic-tangent deformation~\cite{Tsujikawa:2007xu,DeFeliceTsujikawa:2010}
\begin{equation}
F(R)=R-\lambda R_c\,\tanh\!\left(\frac{R}{R_c}\right),
\qquad \lambda>0,\; R_c>0 .
\label{eq:tsujikawa}
\end{equation}
For $R\gg R_c$, the correction approaches a constant and the theory recovers a GR-like regime with an effective cosmological constant. Around $R\sim R_c$, the modification becomes relevant. The smoothness of $F(R)$ and its derivatives makes this model convenient for numerical and phenomenological analyses.

The parameter $\lambda$ controls the amplitude of the hyperbolic-tangent deformation. We adopt $\lambda=0.95$ as a near-unity benchmark and measure curvature in units of $R_c$. Solving Eq.~\eqref{eq:R0_general} with these adopted constants gives four real branches,
\begin{equation}
\frac{R_0}{R_c}\simeq \pm0.447368499,
\qquad
\frac{R_0}{R_c}\simeq \pm1.380894695 .
\end{equation}
In the fiducial analysis, we select the larger positive-curvature branch,
\begin{equation}
R_0\simeq 1.380894695\,R_c ,
\end{equation}
for which
\begin{equation}
F'(R_0)\simeq 0.787606 .
\end{equation}
For this branch, the second derivative is
\begin{equation}
R_c F''(R_0)\simeq0.374301697>0 .
\end{equation}
Using Eq.~\eqref{eq:scalaron_mass_general}, the corresponding scalaron mass is
\begin{equation}
\frac{m_s^2}{R_c}\simeq0.241102534>0 .
\end{equation}
Hence the selected Tsujikawa background satisfies
$F'(R_0)>0$, $F''(R_0)>0$, and $m_s^2>0$.
\\


\paragraph*{\textbf{Model F: Linder Exponential Gravity.}}
Finally, we consider the Linder exponential model~\cite{Linder:2009jz}

\begin{equation}
F(R)=R-\beta R_s\left(1-e^{-R/R_s}\right),
\qquad \beta>0,\; R_s>0 .
\label{eq:linder}
\end{equation}

At high curvature, the exponential term is suppressed, and the theory approaches GR with an effective constant offset. Deviations become relevant near $R\sim R_s$. The first two derivatives are
\begin{equation}
F'(R)=1-\beta e^{-R/R_s},
\qquad
F''(R)=\frac{\beta}{R_s}e^{-R/R_s}.
\label{eq:linder_derivs}
\end{equation}
Thus, $F''(R)>0$ is automatically satisfied for $\beta,R_s>0$, while $F'(R)>0$ restricts the allowed branch.

The value $\beta=2$ is adopted as a standard benchmark controlling the strength of the exponential correction while keeping the selected branch in the positive-coupling regime. For this fiducial value, Eq.~\eqref{eq:R0_general} gives the acceptable positive-curvature branch
\begin{equation}
\frac{R_0}{R_s}\simeq 3.723581613 ,
\end{equation}
with
\begin{equation}
F'(R_0)\simeq 0.951705 .
\end{equation}
At the same fiducial point,
\begin{equation}
R_sF''(R_0)\simeq0.048294653>0 ,
\end{equation}
and Eq.~\eqref{eq:scalaron_mass_general} gives
\begin{equation}
\frac{m_s^2}{R_s}\simeq5.32754816>0 .
\end{equation}
Thus the selected exponential-gravity background satisfies $F'(R_0)>0$, $F''(R_0)>0$, and $m_s^2>0$.
An additional negative curvature solution gives $F'(R_0)<0$ and is therefore discarded.

\medskip

For convenience, the fiducial parameter choices, constant curvature branches, and corresponding charge-rescaling factors are summarized in Table~\ref{Table1}.

In the numerical local-limit analysis below, terms of order $\xi=R_0M^2$ are neglected. Consequently, the absolute normalization of the curvature scales does not enter the leading-order shadow results, and the model dependence is carried primarily by $F'(R_0)$ through $Q_{\rm eff}^2=Q^2/F'(R_0)$.

\begin{table}[htb]
\centering
\caption{Summary of the selected $f(R)$ models. The quantity $F'(R_0)$ determines the effective metric charge through $Q^2_{\rm eff}=Q^2/F'(R_0)$.}
\label{Table1}
\begin{tabular}{|c||c||c||c|}
\hline
Model & Adopted parameters & constant curvature branch $R_0$ & $F'(R_0)$ \\
\hline
\textbf{A}. Starobinsky Quadratic Model
& $\alpha$ free
& $R_0=0$
& $1$ \\
\hline
\textbf{B}. Appleby--Battye Model
& $b=2.18,\;\epsilon_{B}/\mathcal{M}^2=10^{-7}$
& $R_0\simeq4.2969\,\epsilon_{B}$
& $0.985710$ \\
\hline

\textbf{C}. Starobinsky Late-Time Model
& $(\lambda,n)=(1,2)$
& $R_0\simeq1.6374\,R_s$
& $0.868692$ \\
\hline
\textbf{D}. Hu--Sawicki Gravity
& $n=1,\;|f_{R0}^{\rm cos}|=10^{-5.32}$
& $R_0\simeq25.7354\,m_{\rm HS}^2$
& $0.999994$ \\
\hline
\textbf{E}. Tsujikawa Gravity
& $\lambda=0.95$
& $R_0\simeq 1.3808\,R_c$
& $0.787606$ \\
\hline
\textbf{F}. Linder Exponential Gravity
& $\beta=2$
& $R_0\simeq 3.7236\,R_s$
& $0.951705$ \\
\hline
\end{tabular}
\end{table}

Table~\ref{Table1} summarizes the branches. In the local-limit numerical analysis, terms of order $\xi=R_0M^2$ are neglected, leaving the leading model dependence in $F'(R_0)$.


\section{Model-Independent Optical Parametrization}
\label{sec:model_independent_optical}

The charged constant curvature solution derived in Sec.~III has an important consequence for the optical analysis. Although the underlying gravitational Lagrangian may have different functional forms, the metric function entering the null-geodesic equations depends on a given $F(R)$ model only through the constant curvature $R_0$ and the derivative $F'(R_0)$ evaluated on the selected branch. Indeed, the metric function can be written as
\begin{equation}
\label{eq:A_model_independent}
A(r)=1-\frac{2M}{r}+\frac{Q^2}{F'(R_0)r^2}-\frac{R_0}{12}r^2 ,
\end{equation}
where $M$ denotes the black hole mass in geometrized units. This expression shows that, once a constant curvature branch has been fixed, the detailed functional form of $F(R)$ does not enter the optical observables independently. Instead, the model dependence is encoded in the effective pair
\begin{equation}
\left\{ 
{R_0,F'(R_0)}
\right\}.
\end{equation}
Here $R_0$ fixes the effective cosmological-curvature sector, while $F'(R_0)$ rescales the charge contribution in the metric. Equivalently, one may define
\begin{equation}
Q_{\rm eff}^2\equiv \frac{Q^2}{F'(R_0)},
\qquad
\Lambda_{\rm eff}\equiv \frac{R_0}{4},
\end{equation}
so that the geometry is equivalent, at the level of the metric function and null-geodesic observables, to a Reissner--Nordström--(anti-)de Sitter spacetime with an effective metric charge $Q_{\rm eff}$ and an effective cosmological constant $\Lambda_{\rm eff}$. The quantity $Q_{\rm eff}$ should therefore be interpreted as the charge parameter entering the geometry, rather than as a new independent Maxwell charge.

To make this point explicit, we introduce the dimensionless variables
\begin{equation}
x\equiv \frac{r}{M},
\qquad
\epsilon\equiv \frac{Q^2}{F'(R_0)M^2}
=\frac{Q_{\rm eff}^2}{M^2},
\qquad
\xi\equiv R_0M^2 .
\label{eq:dimensionless_params}
\end{equation}
In terms of these quantities, Eq.~\eqref{eq:A_model_independent} becomes
\begin{equation}
A(x)=1-\frac{2}{x}+\frac{\epsilon}{x^2}
-\frac{\xi}{12}x^2 .
\label{eq:A_dimensionless}
\end{equation}
Thus, at the level of photon propagation, different viable $f(R)$ models can be compared through the two dimensionless optical parameters $\epsilon$ and $\xi$.
Therefore, in the dimensionless shadow analysis, the quantities directly constrained by the optical observables are not $R_0$ and $F'(R_0)$ separately, but rather the combinations
\begin{equation}
\epsilon=\frac{Q^2}{F'(R_0)M^2},
\qquad
\xi=R_0M^2 .
\end{equation}
The mapping from $(\epsilon,\xi)$ to the original parameters of a given $F(R)$ model is model dependent. Consequently, EHT shadow-size bounds should be interpreted as constraints on the effective optical parameter space generated by each selected constant curvature model.
The parameter $\epsilon$ controls the effective charge sector, whereas $\xi$ controls the constant curvature contribution.

The radius of the unstable circular photon orbit is obtained from the standard photon-sphere condition for a static and spherically symmetric
spacetime \cite{PerlickTsupko:2022},
\begin{equation}
r_{\rm ph}A'(r_{\rm ph})-2A(r_{\rm ph})=0 .
\label{eq:photon_condition_model_independent}
\end{equation}
Substituting Eq.~\eqref{eq:A_model_independent} into this condition gives
\begin{equation}
r_{\rm ph}^2-3M r_{\rm ph}
+\frac{2Q^2}{F'(R_0)}=0 .
\label{eq:rph_equation_model_independent}
\end{equation}
Therefore, the physically relevant photon-sphere radius is
\begin{equation}
r_{\rm ph}
=
\frac{3M+\sqrt{9M^2-\frac{8Q^2}{F'(R_0)}}}{2}
=
\frac{3M+\sqrt{9M^2-8Q_{\rm eff}^2}}{2}.
\label{eq:rph_model_independent}
\end{equation}
Equation~\eqref{eq:rph_model_independent} shows that the constant curvature $R_0$ does not enter the photon-sphere radius explicitly. Instead, $R_0$ affects the optical appearance through the metric function evaluated at the photon sphere and, for a finite-distance observer, through the redshift factor at the observer position. By contrast, $F'(R_0)$ already enters the photon-sphere radius through the effective charge term.

The reality of the photon-sphere radius requires
\begin{equation}
9M^2-\frac{8Q^2}{F'(R_0)}\geq 0 .
\label{eq:photon_reality_condition}
\end{equation}
This condition gives a model-dependent upper bound on the effective charge contribution. Since the viable branches considered in this work satisfy $F'(R_0)>0$, Eq.~\eqref{eq:photon_reality_condition} can equivalently be written as
\begin{equation}
Q^2\leq \frac{9}{8}M^2F'(R_0) .
\label{eq:charge_bound_effective}
\end{equation}
This is a necessary condition for the existence of a real circular photon orbit in the constant curvature charged branch.
However, this condition is not sufficient by itself for the construction of a physical shadow. The photon sphere must also lie in a static region of the spacetime, which requires
\begin{equation}
A(r_{\rm ph})>0 .
\end{equation}
For a finite-distance static observer, one must also impose
\begin{equation}
A(r_o)>0 .
\end{equation}
In the de Sitter case, this means that the observer should be located outside the photon sphere and inside the cosmological horizon, whereas in the anti-de Sitter case the observer must again remain in a static region where the local tetrad is well defined \cite{StuchlikHledik:2002,
GrenzebachPerlickLammerzahl:2014,
PerlickTsupkoBisnovatyiKogan:2018,
PerlickTsupko:2022}.


\paragraph*{\textbf{Horizon structure and extremality.}}
The existence of a real photon-sphere solution is not by itself sufficient to guarantee a physically admissible black hole spacetime. The horizon structure must also be taken into account. In terms of the dimensionless variables introduced in Eq.~\eqref{eq:dimensionless_params}, the horizon equation $A(r)=0$ becomes
\begin{equation}
-\frac{\xi}{12}x^4+x^2-2x+\epsilon=0,
\label{eq:horizon_dimensionless}
\end{equation}
where $x=r/M$, $\epsilon=Q^2/[F'(R_0)M^2]$, and $\xi=R_0M^2$. For a de Sitter branch, a physical static black hole region requires the photon sphere to lie outside the event horizon and inside the cosmological horizon,
\begin{equation}
r_h<r_{\rm ph}<r_c,
\qquad
A(r_{\rm ph})>0 .
\label{eq:physical_static_region}
\end{equation}

The extremal charged black hole boundary is obtained from the simultaneous conditions
\begin{equation}
A(x_e)=0,
\qquad
A'(x_e)=0 .
\end{equation}
These give
\begin{equation}
x_e-1-\frac{\xi x_e^3}{6}=0,
\label{eq:extremal_radius}
\end{equation}
together with
\begin{equation}
\epsilon_{\rm ext}
=
x_e-\frac{\xi x_e^4}{12}.
\label{eq:extremal_epsilon}
\end{equation}

For de Sitter branches, the double-root equations may also admit a large-radius solution associated with the merger of the black hole and cosmological horizons. In the present analysis, we select the root that continuously approaches the Reissner--Nordstr\"om extremal solution $x_e=1$ as $\xi\to0$, since this is the charged black hole extremality relevant to the local regime considered here.

In the controlled local quasi-asymptotically flat regime
$|\xi|\ll1$ used in the numerical shadow analysis, these relations
reduce to
\begin{equation}
x_e\simeq1,
\qquad
\epsilon_{\rm ext}\simeq1,
\end{equation}
so that
\begin{equation}
\frac{Q_{\rm ext}}{M}
\simeq
\sqrt{F'(R_0)} .
\label{eq:Qext_local}
\end{equation}
Thus the maximum admissible charge is model dependent through the constant curvature value of $F'(R_0)$.

For the six fiducial branches listed in Table~\ref{Table1}, the local-limit extremal charge ratios are approximately
\[
\frac{Q_{\rm ext}}{M}
=
1.00000,\;
0.99283,\;
0.93204,\;
0.999997,\;
0.88747,\;
0.97555
\]
for Models A--F, respectively. Hence the largest charge used in the benchmark analysis, $Q/M=0.8$, remains below the extremal value for all six models. The relatively large charge ratios adopted here should be regarded as exploratory benchmark values used to enhance the optical sensitivity to the effective charge sector. They are not intended as estimates of the actual net electric charges of M87$^{*}$ or Sgr~A$^{*}$. At this charge, the corresponding event-horizon radii are approximately
\[
\frac{r_h}{M}
=
1.60000,\;
1.59222,\;
1.51309,\;
1.599997,\;
1.43291,\;
1.57230,
\]
whereas the photon-sphere radii are
\[
\frac{r_{\rm ph}}{M}
=
2.48489,\;
2.47542,\;
2.38120,\;
2.48488,\;
2.29046,\;
2.45134 .
\]
Therefore $r_h<r_{\rm ph}$ and $A(r_{\rm ph})>0$ for every
fiducial model at $Q/M=0.8$, and consequently throughout the lower
charge values used in the benchmark grid. For the small positive
values of $\xi$ relevant to the controlled local regime, the
cosmological horizon is parametrically large,
$r_c/M\sim\sqrt{12/\xi}\gg r_{\rm ph}/M$.


The critical impact parameter associated with the photon sphere is
\begin{equation}
b_{\rm ph}
=
\frac{r_{\rm ph}}{\sqrt{A(r_{\rm ph})}} .
\label{eq:bph_model_independent}
\end{equation}
Using Eq.~\eqref{eq:A_model_independent}, this becomes
\begin{equation}
b_{\rm ph}
=
\frac{r_{\rm ph}}
{\sqrt{
1-\dfrac{2M}{r_{\rm ph}}
+\dfrac{Q^2}{F'(R_0)r_{\rm ph}^2}
-\dfrac{R_0}{12}r_{\rm ph}^2
}} .
\label{eq:bph_explicit_model_independent}
\end{equation}
For a static observer located at a finite radius $r_o$, the projected shadow radius is
\begin{equation}
R_{\rm sh}(r_o)
=
\sqrt{A(r_o)}\,b_{\rm ph}.
\label{eq:Rsh_finite_model_independent}
\end{equation}
In the local quasi-asymptotically flat limit, where $A(r_o)\simeq1$, this reduces to
\begin{equation}
R_{\rm sh}
\simeq
b_{\rm ph}
=
\frac{r_{\rm ph}}
{\sqrt{
1-\dfrac{2M}{r_{\rm ph}}
+\dfrac{Q^2}{F'(R_0)r_{\rm ph}^2}
-\dfrac{R_0}{12}r_{\rm ph}^2
}} .
\label{eq:Rsh_model_independent}
\end{equation}
Equations~\eqref{eq:rph_model_independent} and \eqref{eq:Rsh_model_independent} summarize the model-independent optical structure of the constant curvature charged $f(R)$ black hole. The photon-sphere radius is controlled by the effective charge factor ${Q^2}/{F'(R_0)}$, while the shadow radius depends on both ${Q^2}/{F'(R_0)}$ and $R_0$.

This structure also implies an optical degeneracy among different $F(R)$ models. Two distinct models, labeled by $i$ and $j$ lead to the same metric function and hence to the same photon-sphere and shadow observables if
\begin{equation}
R_0^{(i)}=R_0^{(j)}\, ,
\qquad
\frac{Q_i^2}{F_i'\left(R_0^{(i)}\right)}
=
\frac{Q_j^2}{F_j'\left(R_0^{(j)}\right)} .
\end{equation}
In terms of the dimensionless optical variables, this exact degeneracy is equivalently expressed as
\begin{equation}
\xi_i=\xi_j \, ,
\qquad
\epsilon_i=\epsilon_j .
\end{equation}
For a fixed physical charge $Q$ and a fixed black hole mass $M$, this condition reduces to equality of the effective pairs
\begin{equation}
\left\{ R_0^{(i)},\, F_i'\left(R_0^{(i)}\right) \right\}
=
\left\{ R_0^{(j)},\, F_j'\left(R_0^{(j)} \right) \right\}.
\end{equation}

More generally, an observational degeneracy can occur even when these equalities are not exact. Different $F(R)$ functions may generate sufficiently close values of $(\epsilon,\xi)$, leading to photon-sphere radii and shadow radii that differ by less than the current observational uncertainty. This explains why distinct viable models can remain nearly indistinguishable in the present EHT shadow-size comparison.

Thus EHT shadow data constrain the effective optical combinations $(\epsilon,\xi)$, not an arbitrary $F(R)$ function uniquely; the following comparisons map each selected model into this space.


\section{Shadow Observables and EHT-Motivated Benchmark Analysis}
\label{sec:shadow_eht_benchmark}

We now use the Hamilton--Jacobi formalism to derive the photon effective potential and construct the shadow contours for the constant-curvature charged metric.


\subsection{Null Geodesics, Effective Potential, and Photon-Sphere Radius}
\label{subsec:null_geodesics}

For the metric function \eqref{metric_q}, the line element is
\begin{equation}
ds^2=A(r)dt^2-A^{-1}(r)dr^2-r^2d\Omega^2 ,
\label{eq:metric_null_section}
\end{equation}
where
\begin{equation}
A(r)=1-\frac{2M}{r}+\frac{Q^2}{F'(R_0)r^2}-\frac{R_0}{12}r^2 .
\label{eq:A_null_section}
\end{equation}
Here $M$ denotes the black hole mass in geometrized units, and the effective charge entering the metric is $Q_{\rm eff}^2=Q^2/F'(R_0)$.

To study photon motion, we use the Hamilton--Jacobi formalism \cite{SoroushfarEtAl:2015,SoroushfarEtAl:2016}. The Hamilton--Jacobi equation is
\begin{equation}
\frac{\partial S}{\partial \tau}
=
-\frac{1}{2}g^{\mu\nu}
\frac{\partial S}{\partial x^\mu}
\frac{\partial S}{\partial x^\nu},
\label{eq:HJ}
\end{equation}
where $S$ is the Jacobi action and $\tau$ is an affine parameter along the geodesic. Owing to stationarity and spherical symmetry, the action can be separated as
\begin{equation}
S=
\frac{1}{2}\mu_p^2\tau
-Et
+S_r(r)
+S_\theta(\theta)
+L\phi,
\label{eq:jaction}
\end{equation}
where $\mu_p$ is the rest mass of the test particle, while $E$ and $L$ are the conserved energy and azimuthal angular momentum, respectively. For photons, we set $\mu_p=0$. Substituting Eq.~\eqref{eq:jaction} into Eq.~\eqref{eq:HJ}, one obtains the radial equation for null geodesics in the form
\begin{equation}
\left(\frac{dr}{d\tau}\right)^2+V_{\rm eff}(r)=0 ,
\label{eq:radial_null}
\end{equation}
where the effective potential is
\begin{equation}
V_{\rm eff}(r)
=
\frac{A(r)}{r^2}\left(\mathcal{K}+L^2\right)-E^2 .
\label{eq:veff}
\end{equation}
Here $\mathcal{K}$ is the separation constant associated with the angular part of the Hamilton--Jacobi equation. Because the spacetime is spherically symmetric, the photon motion may equivalently be restricted to the equatorial plane without loss of generality.

The photon sphere is determined by unstable circular null orbits. These orbits satisfy
\begin{equation}
V_{\rm eff}(r_{\rm ph})=0,\qquad
\left.\frac{dV_{\rm eff}}{dr}\right|_{r=r_{\rm ph}}=0 .
\end{equation}
With the sign convention used in Eq.~\eqref{eq:radial_null}, the unstable branch corresponds to a local maximum of $V_{\rm eff}$, namely
\begin{equation}
\left.\frac{d^2V_{\rm eff}}{dr^2}\right|_{r=r_{\rm ph}}<0 .
\end{equation}
Equivalently, these conditions reduce to the standard photon-sphere equation
\begin{equation}
r_{\rm ph}A'(r_{\rm ph})-2A(r_{\rm ph})=0 ,
\label{eq:rph_condition}
\end{equation}
where the prime denotes differentiation with respect to $r$. For the metric function \eqref{eq:A_null_section}, Eq.~\eqref{eq:rph_condition} becomes
\begin{equation}
r_{\rm ph}^2-3M r_{\rm ph}
+\frac{2Q^2}{F'(R_0)}=0 .
\label{eq:rph_specific}
\end{equation}
Thus the physically relevant photon-sphere radius is the larger root,
\begin{equation}
r_{\rm ph}
=
\frac{3M+\sqrt{9M^2-8{Q^2_{\rm eff}}}}{2}.
\label{eq:rph_solution}
\end{equation}
As in Sec.~\ref{sec:model_independent_optical}, $r_{\rm ph}$ depends on $Q^2_{\rm eff}$, while $R_0$ also affects the shadow size through $A(r_{\rm ph})$.

\begin{figure}[htb]
\centering
\includegraphics[width=0.9\textwidth]{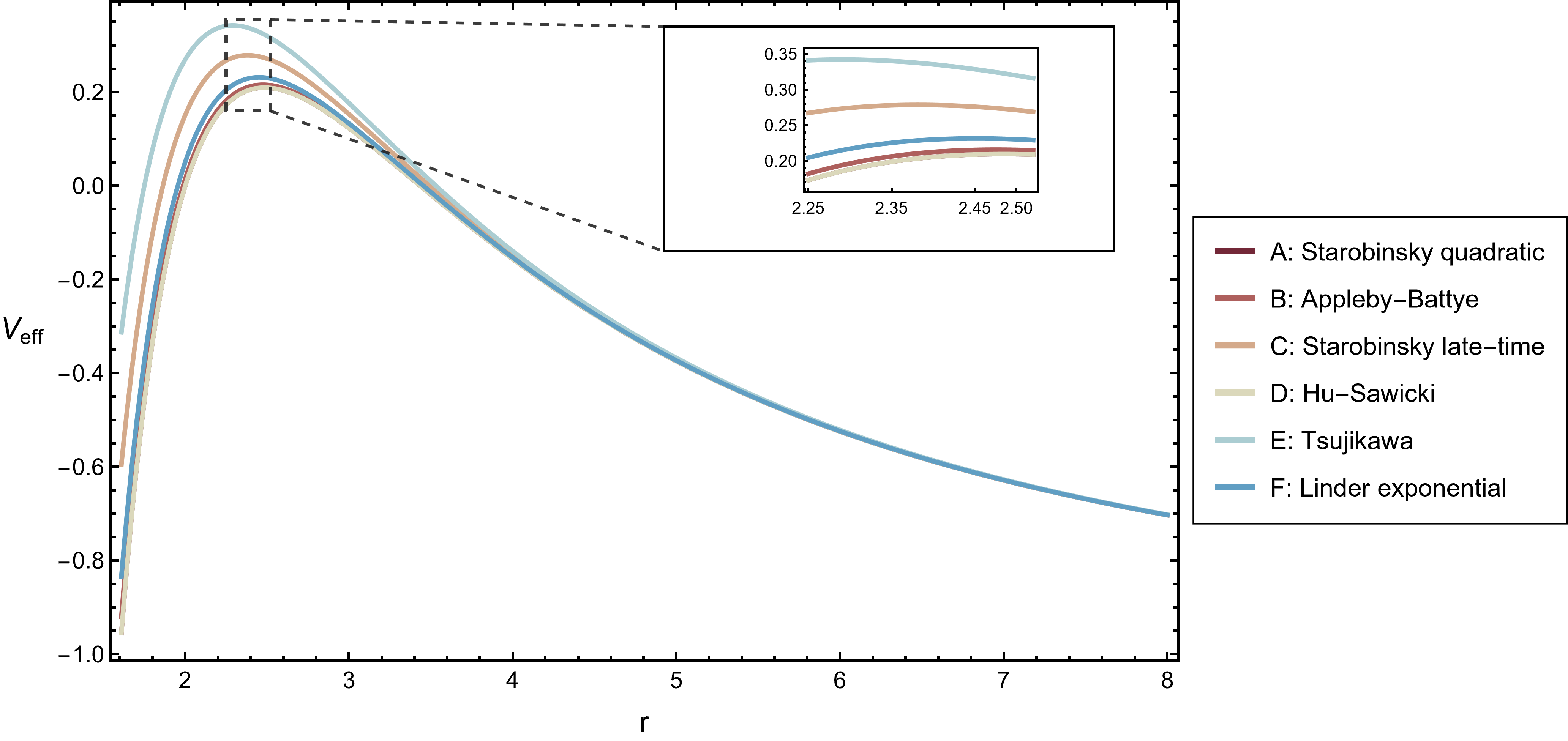}
\caption{Effective potential $V_{\rm eff}(r)$ for null geodesics around the charged constant curvature $F(R)$ black hole for the six representative models considered in this work, with $M=1$, $Q/M=0.8$, $L=5$, $E=1$, and $\mathcal{K}=0$. The local maximum of each curve occurs at the corresponding unstable photon-sphere radius. The dashed rectangle and the inset show a magnified view of the near-peak region, where the differences among the selected constant curvature branches are most transparent.}
\label{fig:Veff_models}
\end{figure}

Figure~\ref{fig:Veff_models} displays the radial effective potential $V_{\rm eff}(r)$ for null geodesics in the charged constant curvature $F(R)$ black hole background for the six representative models considered in this work. For this comparison, we set $M=1$, $Q/M=0.8$, $L=5$, $E=1$, and $\mathcal{K}=0$, while the value of $F'(R_0)$ is fixed by the selected constant curvature branch of each model. For all cases, the effective potential develops a local maximum in the strong-field region. The radial position of this maximum coincides with the unstable photon-sphere radius determined by $r_{\rm ph}A'(r_{\rm ph})-2A(r_{\rm ph})=0$. The critical circular photon trajectory additionally satisfies $V_{\rm eff}(r_{\rm ph})=0$, which fixes the corresponding critical impact parameter and hence the shadow radius.


Although the overall radial behavior is qualitatively similar for all six models, the inset of Fig.~\ref{fig:Veff_models} shows that the near-peak region is sensitive to the selected $F(R)$ branch. For the adopted value $Q/M=0.8$, \textbf{Model E} (Tsujikawa Gravity) produces the highest effective-potential peak, followed by \textbf{Model C} (Starobinsky Late-Time Gravity) and \textbf{Model F} (Linder Exponential Gravity). \textbf{Model B} (Appleby--Battye Gravity) gives a smaller peak, whereas \textbf{Models D} (Hu--Sawicki Gravity) and \textbf{A} (Starobinsky Quadratic Gravity) give the lowest and nearly degenerate peak values.

The ordering of the peak heights is therefore
\begin{equation}
V_{\rm eff,max}^{(E)}
>
V_{\rm eff,max}^{(C)}
>
V_{\rm eff,max}^{(F)}
>
V_{\rm eff,max}^{(B)}
>
V_{\rm eff,max}^{(D)}
\simeq
V_{\rm eff,max}^{(A)} .
\end{equation}
These differences arise primarily from the model-dependent effective charge contribution $Q^2/F'(R_0)$ in the metric. They modify both the location and height of the potential barrier but do not affect the circularity of the shadow, since the spacetime remains static and
spherically symmetric. 

Thus the near-peak differences primarily reflect $Q_{\rm eff}^2$; $R_0$ remains in the general finite-distance geometry.


\subsection{Finite-Distance Shadow Radius and Shadow Contours}
\label{subsec:finite_distance_shadow}

We now specify the observer's position in order to define the shadow radius for a static observer at finite distance
\cite{Perlick:2004,PerlickTsupko:2022}. Since the metric function contains the constant curvature term $-R_0r^2/12$, the spacetime is not asymptotically flat for $R_0\neq0$. In particular, for the de Sitter branches considered in this work, a cosmological horizon is present and the observer cannot be placed at spatial infinity. We therefore consider a static observer located at a finite radial position $r_o$, outside the photon sphere and, for $R_0>0$, inside the cosmological horizon. The physically relevant domain is
\begin{equation}
r_{\rm ph}<r_o<r_c ,
\label{eq:observer_domain}
\end{equation}
where $r_c$ denotes the cosmological horizon.

The critical impact parameter associated with the unstable circular photon orbit is obtained from the condition $V_{\rm eff}(r_{\rm ph})=0$. Since the effective potential contains the angular combination $(\mathcal{K}+L^2)$, we define
\begin{equation}
b_{\rm ph}^2\equiv \frac{\mathcal{K}+L^2}{E^2},
\qquad
b_{\rm ph}=\frac{r_{\rm ph}}{\sqrt{A(r_{\rm ph})}}.\label{eq:bph}
\end{equation}
If the photon motion is restricted to the equatorial plane, one may set $\mathcal{K}=0$, in which case $b_{\rm ph}=L/E$.

The angular radius of the shadow measured by a static observer at $r_o$ is
\begin{equation}
\sin^2\alpha_{\rm sh}
=
\frac{A(r_o)b_{\rm ph}^2}{r_o^2}.
\label{eq:angular_shadow}
\end{equation}
Equivalently, the projected shadow radius on the local observer's sky can be written as
\begin{equation}
R_{\rm sh}(r_o)
=
r_o\sin\alpha_{\rm sh}
=
\sqrt{A(r_o)}\,
\frac{r_{\rm ph}}{\sqrt{A(r_{\rm ph})}} .
\label{eq:Rsh_finite_observer}
\end{equation}
In the numerical comparison with the EHT-inferred shadow-size
intervals, we restrict the analysis to a controlled local
quasi-asymptotically flat regime. Introducing
\[
y_o\equiv \frac{r_o}{M},
\qquad
\epsilon\equiv
\frac{Q^2}{F'(R_0)M^2},
\qquad
\xi\equiv R_0M^2,
\]
the metric function at the observer position can be written as
\begin{equation}
A(r_o)
=
1-\frac{2}{y_o}
+\frac{\epsilon}{y_o^2}
-\frac{\xi y_o^2}{12}.
\end{equation}
The local quasi-asymptotically flat limit, therefore, requires
\begin{equation}
\frac{2}{y_o}\ll1,
\qquad
\frac{\epsilon}{y_o^2}\ll1,
\qquad
|\xi|y_o^2\ll1,
\label{eq:local_observer_limit}
\end{equation}
together with $|\xi|\ll1$ on the near-black hole scale.

In this regime,
\begin{equation}
\sqrt{A(r_o)}
\simeq
1-\frac{1}{y_o}
+\frac{\epsilon}{2y_o^2}
-\frac{\xi y_o^2}{24}
+\mathcal{O}\!\left[(A(r_o)-1)^2\right],
\end{equation}
so that the finite-distance shadow radius becomes
\begin{equation}
R_{\rm sh}^{(o)}
=
\sqrt{A(r_o)}\,b_{\rm ph}
\simeq
b_{\rm ph}.
\label{eq:Rsh_quasi_asymptotic}
\end{equation}
Accordingly, the numerical shadow radii and the subsequent EHT comparison presented below are evaluated in this controlled local limit rather than by placing the observer at spatial infinity.
The full finite-distance expression,
\[
R_{\rm sh}^{(o)}
=
\sqrt{A(r_o)}\,
\frac{r_{\rm ph}}{\sqrt{A(r_{\rm ph})}},
\]
remains the appropriate general expression when the observer-scale curvature correction is not negligible.

For visualization purposes, we introduce two Cartesian coordinates $(\lambda,\psi)$ on the local image plane of the observer. Since the spacetime is static and spherically symmetric, the shadow boundary is a circle on this plane. Therefore, in the local quasi-asymptotically flat limit, the shadow contour can be parametrized as
\begin{equation}
\lambda=R_{\rm sh}\cos\varphi,
\qquad
\psi=R_{\rm sh}\sin\varphi,
\qquad
0\leq\varphi<2\pi ,
\label{eq:shadow_parametric}
\end{equation}
or equivalently
\begin{equation}
\lambda^2+\psi^2=R_{\rm sh}^2 .
\label{eq:shadow_circle}
\end{equation}
Here $R_{\rm sh}$ is evaluated using the local-limit expression in Eq.~\eqref{eq:Rsh_quasi_asymptotic}. Thus, unlike the rotating case, no displacement or deformation appears; the effect of the $f(R)$ model and of the charge enters only through the value of the shadow radius.

Using Eq.~\eqref{eq:rph_solution} together with the local-limit shadow relation in Eq.~\eqref{eq:Rsh_quasi_asymptotic}, we now evaluate the photon-sphere radius and the corresponding shadow radius for the six benchmark models. The numerical results for the charge values used in the shadow plots are reported in Table~\ref{Table2}.


\begin{table}[htb]
\centering
\caption{Photon-sphere radius $r_{\rm ph}$ and shadow radius $R_{\rm sh}\simeq b_{\rm ph}$ for the six selected $f(R)$ models and different values of the charge parameter $Q$. We work in geometrized units with $M=1$ and use the local quasi-asymptotically
flat limit, for which the constant curvature contribution is negligible on the near-black hole scale.}
\label{Table2}

\begin{tabular}{|c||c|c||c|c||c|c||c|c||c|c|}
\hline
& \multicolumn{2}{|c||}{$Q=0$}
& \multicolumn{2}{|c||}{$Q=0.2$}
& \multicolumn{2}{|c||}{$Q=0.4$}
& \multicolumn{2}{|c||}{$Q=0.6$}
& \multicolumn{2}{|c|}{$Q=0.8$}
\\
\cline{2-11}

Model
& $r_{\rm ph}$ & $R_{\rm sh}$
& $r_{\rm ph}$ & $R_{\rm sh}$
& $r_{\rm ph}$ & $R_{\rm sh}$
& $r_{\rm ph}$ & $R_{\rm sh}$
& $r_{\rm ph}$ & $R_{\rm sh}$
\\
\hline\hline

\textbf{Model A} (Starobinsky Quadratic)
& 3.00000 & 5.19615
& 2.97309 & 5.16124
& 2.88924 & 5.05298
& 2.73693 & 4.85869
& 2.48489 & 4.54599
\\
\hline

\textbf{Model B} (Appleby--Battye)
& 3.00000 & 5.19615
& 2.97270 & 5.16073
& 2.88757 & 5.05083
& 2.73271 & 4.85335
& 2.47542 & 4.53451
\\
\hline

\textbf{Model C} (Starobinsky Late-Time)
& 3.00000 & 5.19615
& 2.96898 & 5.15591
& 2.87173 & 5.03047
& 2.69213 & 4.80222
& 2.38120 & 4.42162
\\
\hline

\textbf{Model D} (Hu--Sawicki)
& 3.00000 & 5.19615
& 2.97309 & 5.16124
& 2.88924 & 5.05298
& 2.73693 & 4.85869
& 2.48488 & 4.54598
\\
\hline

\textbf{Model E} (Tsujikawa)
& 3.00000 & 5.19615
& 2.96575 & 5.15173
& 2.85783 & 5.01264
& 2.65578 & 4.75666
& 2.29046 & 4.31545
\\
\hline

\textbf{Model F} (Linder Exponential)
& 3.00000 & 5.19615
& 2.97171 & 5.15945
& 2.88339 & 5.04545
& 2.72207 & 4.83993
& 2.45134 & 4.50542
\\
\hline

\end{tabular}
\end{table}


As shown in Table~\ref{Table2}, increasing the charge parameter decreases both $r_{\rm ph}$ and $R_{\rm sh}$ for all selected models. For a fixed nonzero charge, \textbf{Model E} (Tsujikawa) gives the smallest shadow radius, whereas \textbf{Models A} and \textbf{D} give the largest and nearly degenerate values.
The ordering follows from the effective charge contribution $Q^2/F'(R_0)$: a smaller value of $F'(R_0)$ produces a larger effective charge contribution and hence a smaller photon-sphere and shadow radius.


\subsection{Shadow morphology and charge dependence}
\label{subsec:shadow_morphology}

\begin{figure}[H]
\centering
{\includegraphics[width=0.9\textwidth]{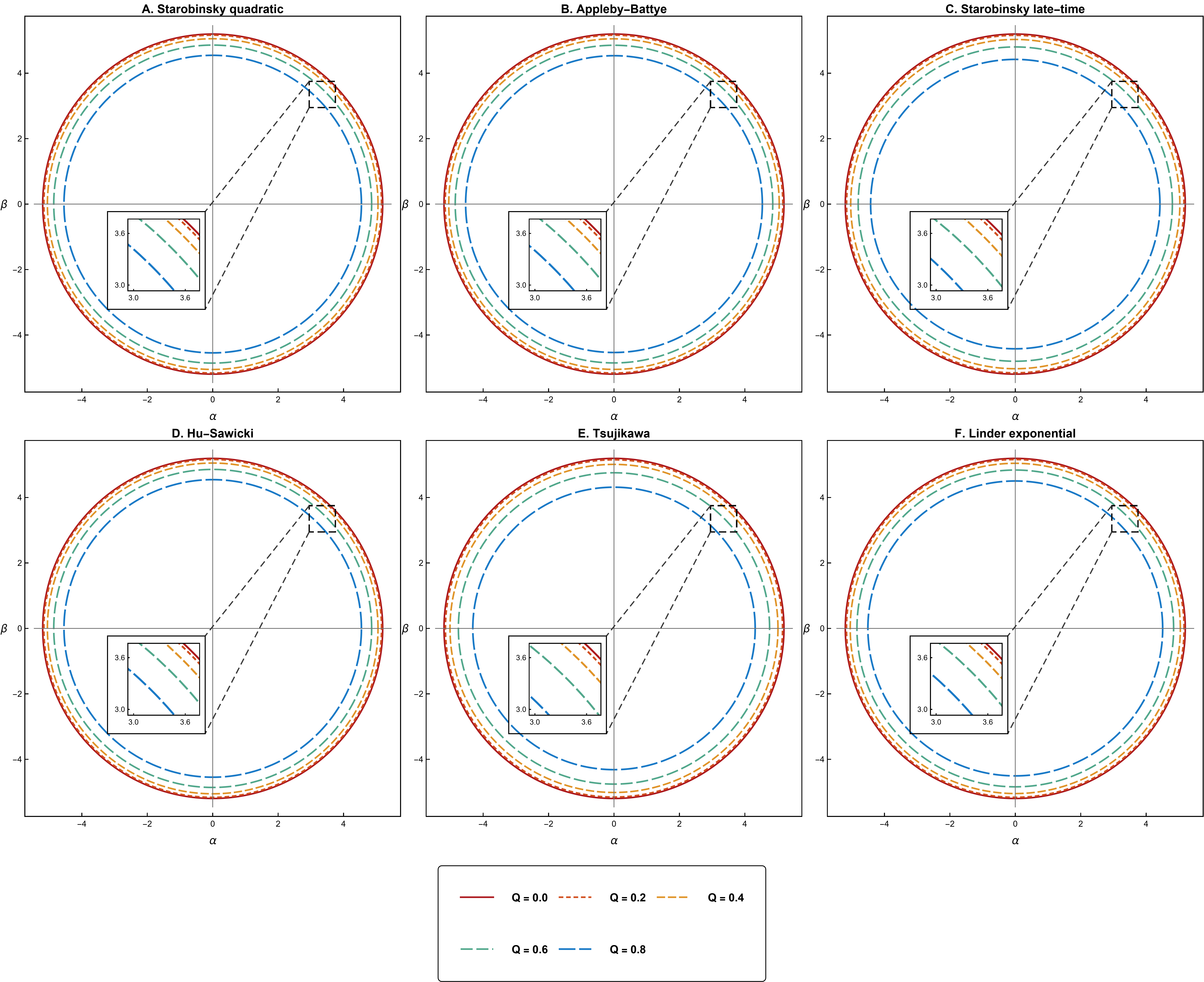}}
\caption{\small Shadow contours in the celestial plane $(\lambda,\psi)$ for the six selected $f(R)$ models and the charge values $Q/M=0,\,0.2,\,0.4,\,0.6,$ and $0.8$. The contours remain circular because the spacetime is static and spherically symmetric. Increasing $Q/M$ decreases the shadow radius.}
\label{fig:shadow_contours_all_models}
\end{figure}

Figure~\ref{fig:shadow_contours_all_models} confirms the circular contours predicted by Eq.~\eqref{eq:shadow_circle}: the $Q/M=0$ contour is outermost and the $Q/M=0.8$ contour innermost. Increasing $Q/M$ lowers the critical impact parameter through $Q^2/F'(R_0)$, while inter-model variations are smaller than the charge dependence for these benchmarks.


\begin{figure}[H]
\centering
\includegraphics[width=0.7\textwidth]{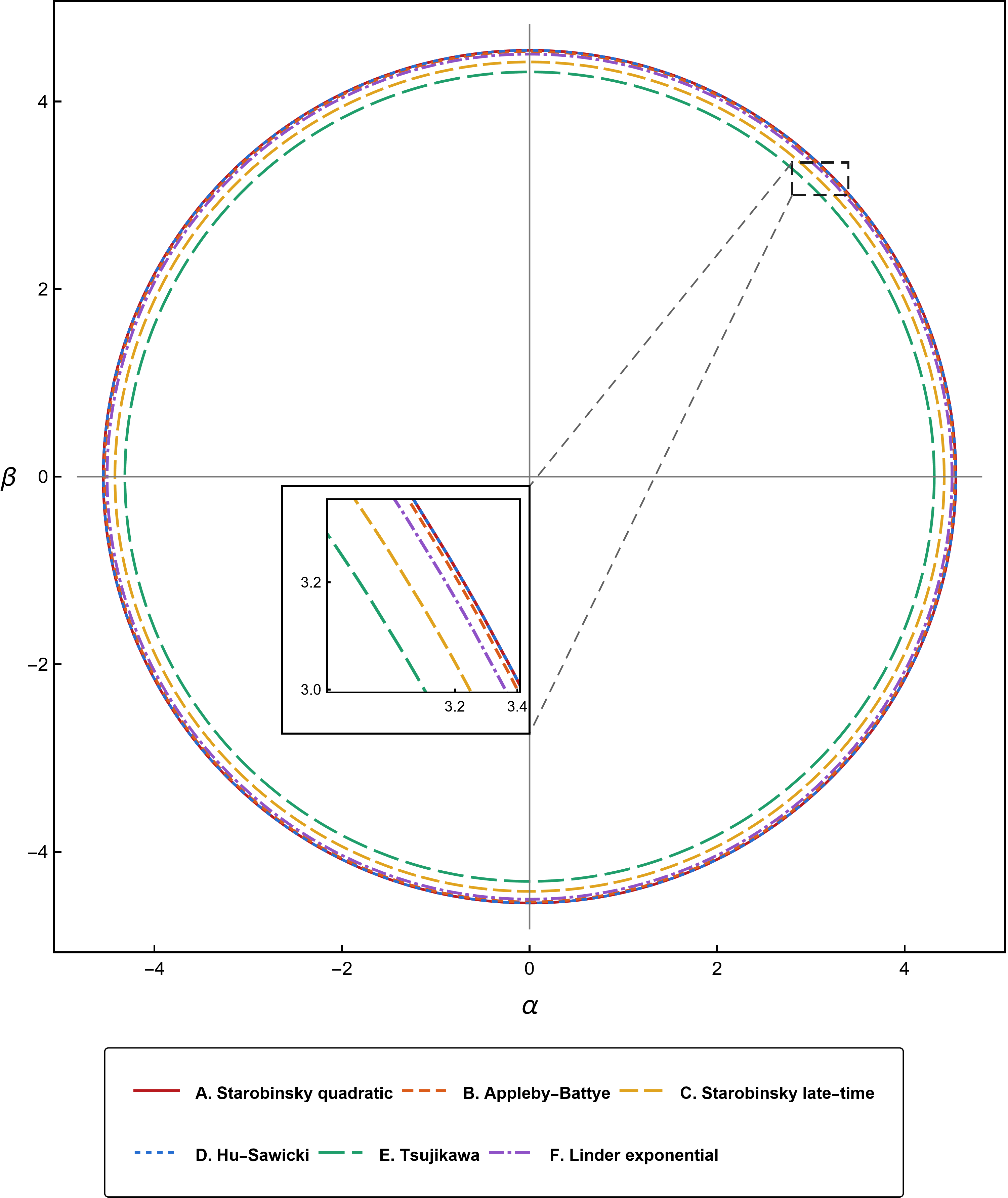}
\caption{\small Comparison of the shadow contours for the six selected $f(R)$ models at fixed charge $Q/M=0.8$. The model dependence appears only as a change in the circular shadow radius.}
\label{fig:shadow_fixed_Q}
\end{figure}


Figure~\ref{fig:shadow_fixed_Q} compares the shadow contours of the six models for the fixed charge value $Q/M=0.8$, where the differences among the selected benchmark branches are most visible. The model dependence appears only through changes in the circular shadow radius. \textbf{Model E} (Tsujikawa Gravity) gives the smallest shadow, followed by \textbf{Model C} (Starobinsky Late-Time Gravity), \textbf{Model F} (Linder Exponential Gravity), and \textbf{Model B} (Appleby--Battye Gravity), whereas \textbf{Models D} (Hu--Sawicki Gravity) and \textbf{A} (Starobinsky Quadratic Gravity) give the largest and nearly degenerate shadows. Thus, for the adopted benchmark branches,
\[
R_{\rm sh}^{(E)}
<
R_{\rm sh}^{(C)}
<
R_{\rm sh}^{(F)}
<
R_{\rm sh}^{(B)}
<
R_{\rm sh}^{(D)}
\lesssim
R_{\rm sh}^{(A)} .
\]
This ordering follows primarily from the effective charge contribution $Q^2/F'(R_0)$: smaller values of $F'(R_0)$ correspond to a larger effective charge and therefore to a smaller photon-sphere and shadow radius.


\subsection{EHT-Motivated Comparison of the Benchmark Models}
\label{subsec:eht_benchmark_comparison}

\begin{figure}[htb]
\centering
\includegraphics[width=0.95\textwidth]{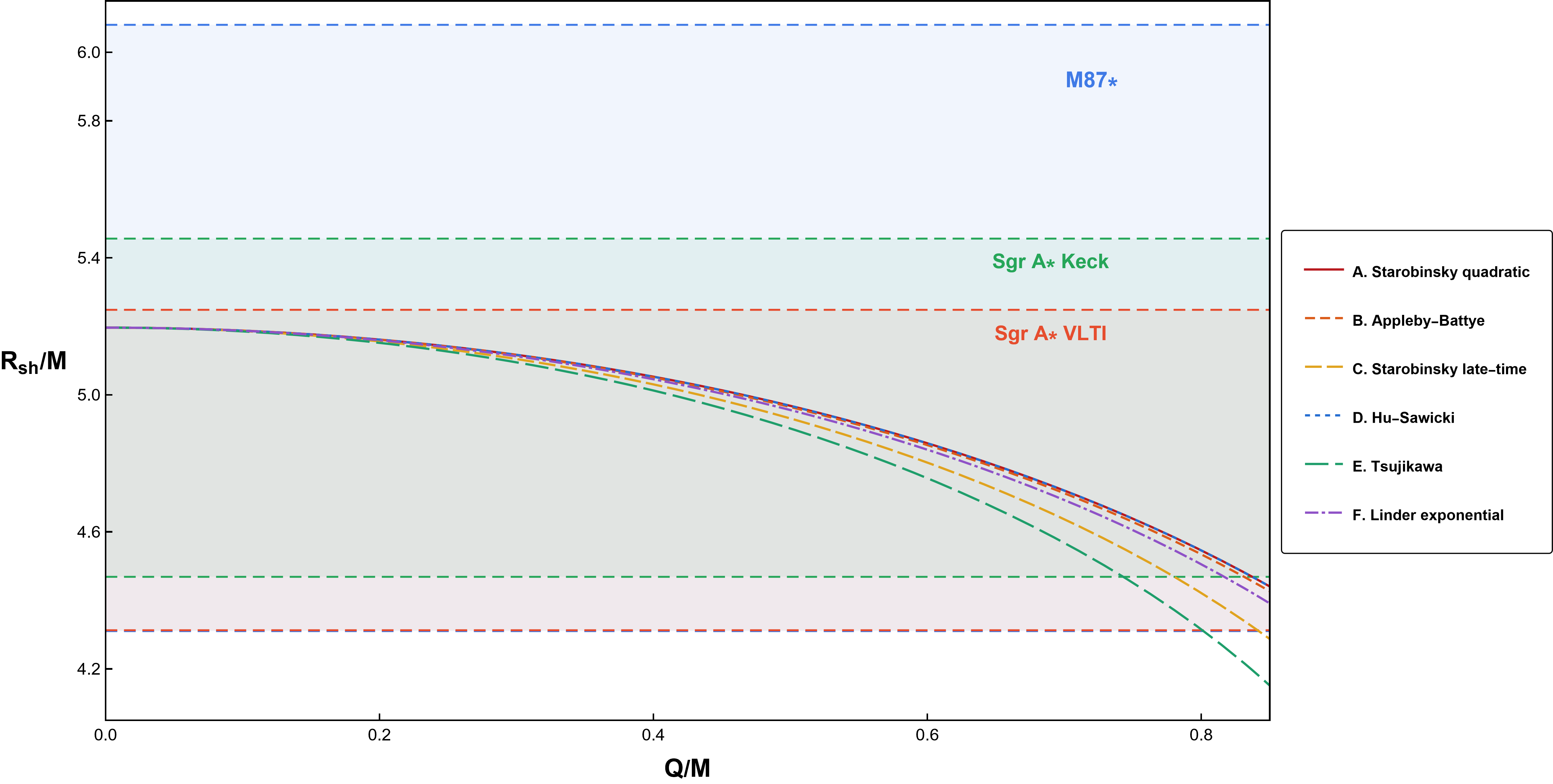}
\caption{\small Shadow radius $R_{\rm sh}/M$ as a function of the dimensionless charge $Q/M$ for the six fiducial constant-curvature $f(R)$ models. The shaded regions and dashed boundaries indicate the EHT-inferred shadow-size intervals for M87$^{*}$, Sgr~A$^{*}$--VLTI, and Sgr~A$^{*}$--Keck. Increasing $Q/M$ decreases the predicted shadow radius for all six models, while the model-to-model differences become more visible toward the high-charge regime.}
\label{fig:eht_benchmark_Q}
\end{figure}

Before extracting parameter bounds, we first examine the general dependence of the shadow radius on the charge parameter for the six fiducial constant-curvature branches. Figure~\ref{fig:eht_benchmark_Q} shows $R_{\rm sh}/M$ as a function of $Q/M$, together with the EHT-inferred intervals for M87$^{*}$ and Sgr~A$^{*}$. For all models, increasing $Q/M$ decreases $R_{\rm sh}/M$. This behavior follows directly from the effective charge contribution $Q^2/F'(R_0)$, which reduces the photon-sphere radius and consequently the critical impact parameter.

The EHT-inferred intervals used here should be interpreted as phenomenological shadow-size constraints rather than as direct measurements of an ideal vacuum photon shadow. The present analysis does not include black hole spin, plasma effects, accretion flow structure, radiative transfer, or image-reconstruction systematics.
Accordingly, the resulting bounds should be understood as illustrative strong-field constraints within the static and spherically symmetric framework adopted in this work
\cite{EHTM87_I_2019,EHTM87_VI_2019,
EHTSgrA_I_2022,EHTSgrA_VI_2022,
GrallaHolzWald:2019,VagnozziEtAl:2023}.

For any fixed nonzero charge in the adopted grid, \textbf{Model E} (Tsujikawa Gravity) gives the smallest shadow radius, followed by \textbf{Model C} (Starobinsky Late-Time Gravity), \textbf{Model F} (Linder Exponential Gravity), and \textbf{Model B} (Appleby--Battye Gravity), while \textbf{Models D} (Hu--Sawicki Gravity) and \textbf{A} (Starobinsky Quadratic Gravity) give the largest and nearly degenerate values. The corresponding ordering is
\[
R_{\rm sh}^{(E)}
<
R_{\rm sh}^{(C)}
<
R_{\rm sh}^{(F)}
<
R_{\rm sh}^{(B)}
<
R_{\rm sh}^{(D)}
\lesssim
R_{\rm sh}^{(A)} .
\]
At $Q/M=0$, all six branches reduce to the same Schwarzschild shadow radius, $R_{\rm sh}/M=3\sqrt{3}\simeq5.19615$.

Comparing these benchmark predictions with the EHT-inferred intervals shows that all six fiducial branches remain compatible with both M87$^{*}$ and Sgr~A$^{*}$--VLTI throughout the adopted charge grid $Q/M=0,\,0.2,\,0.4,\,0.6,$ and $0.8$. The Sgr~A$^{*}$--Keck interval becomes more restrictive at the largest charge considered. At $Q/M=0.8$, the benchmark predictions of Models C and E fall below the Keck lower shadow-size bound, whereas Models A, B, D, and F remain compatible. For $Q/M\leq0.6$, all six benchmark branches satisfy the three observational intervals.

The EHT bands above serve as benchmark checks; the next section varies the underlying model parameters.


\section{Parameter-Space Constraints from EHT Shadow Observations}
\label{sec:eht_parameter_constraints}

We now scan each model's benchmark parameter domain while fixing the remaining parameters and selecting the admissible constant-curvature branch at each point. Predicted shadows are compared with the M87$^*$ and Sgr~A$^*$ EHT intervals.

In the numerical implementation, all curvature scales are expressed in units of the black hole mass. Working in units $G=c=1$ and setting $M=1$, the relevant dimensionless combinations are $\epsilon_{B}M^2$, $R_sM^2$, $m_{\rm HS}^2M^2$, and $R_cM^2$.
Table~\ref{Table1} specifies the algebraic constant curvature branches of the benchmark models and the corresponding values of $F'(R_0)$. For the shadow comparison performed below, we use the local quasi-asymptotically flat regime in which the curvature contribution on the near-black hole scale is negligible, consistently with Eq.~\eqref{eq:Rsh_quasi_asymptotic}.

Throughout the parameter scans, only constant curvature branches satisfying $F'(R_0)>0$, $F''(R_0)>0$, and $m_s^2>0$ are retained. Thus, the EHT comparison is performed within the locally stable branch of each model rather than over arbitrary solutions of the constant curvature equation.
The selected $z_D$ interval also remains within the locally stable Hu--Sawicki branch, with $F''(R_0)>0$ and $m_s^2>0$ throughout the scan.

For a given model parameter $p$ and fixed charge $Q$, we define the EHT-compatible parameter region as
\begin{equation}
\mathcal{P}_{\rm EHT}^{(X)}(Q)
=
\left\{
p\in I_p
\;\middle|\;
R_{\rm sh,min}^{(X)}
\leq
R_{\rm sh}(p,Q)
\leq
R_{\rm sh,max}^{(X)}
\right\},
\label{eq:eht_allowed_region}
\end{equation}
where $I_p$ is the displayed scan interval for the parameter $p$, and $X$ denotes the observational data set. The quantity $R_{\rm sh}(p,Q)$ is computed from the shadow-radius relation derived in Sec.~\ref{sec:shadow_eht_benchmark}, with the model-dependent values of $R_0$ and $F'(R_0)$ evaluated on the corresponding constant curvature branch.

In the following comparison, the shadow radius is expressed in units of the black hole mass, so that the dimensionless observable is $R_{\rm sh}/M$.

For M87$^{*}$, we use the dimensionless shadow-size interval inferred from the EHT observations \cite{EHTM87_I_2019,EHTM87_VI_2019,
KocherlakotaEtAl:2021},
\begin{equation}
\left(\frac{R_{\rm sh}}{M}\right)_{\rm M87^{*}}
\in[4.31,6.08],
\label{eq:m87_interval}
\end{equation}
For Sgr~A$^{*}$, we use the two observational intervals associated with the VLTI and Keck mass-to-distance priors \cite{EHTSgrA_I_2022,EHTSgrA_VI_2022},
\begin{equation}
\left(\frac{R_{\rm sh}}{M}\right)_{\rm VLTI}
\in[4.313,5.248],
\label{eq:vlti_interval}
\end{equation}
and
\begin{equation}
\left(\frac{R_{\rm sh}}{M}\right)_{\rm Keck}
\in[4.469,5.456].
\label{eq:keck_interval}
\end{equation}
The unrounded values are retained in the numerical calculations and in the interpolation used to extract the parameter bounds.

The parameter intervals reported below are obtained by applying Eq.~\eqref{eq:eht_allowed_region} to the numerical scans and by linearly interpolating between adjacent numerical points. Therefore, these bounds should be interpreted as approximate EHT-compatible regions within the displayed parameter ranges, rather than as full cosmological posterior constraints on the original $F(R)$ parameters.

It is useful to compare these EHT-compatible intervals with the information obtained from cosmological and weak-field studies of viable $F(R)$ gravity. Such studies usually constrain background and perturbative quantities, such as the expansion history, the growth of matter perturbations, the effective gravitational coupling, or deviation parameters measuring departures from the $\Lambda$CDM limit, rather than the black hole shadow radius directly~\cite{SotiriouFaraoni:2010,DeFeliceTsujikawa:2010,PerezRomero:2017}. Therefore, the comparison made here should be understood qualitatively. A parameter region compatible with the EHT shadow-size interval is not automatically a full cosmological best-fit region, and a cosmologically motivated branch may still be restricted by the strong-field shadow bound if it predicts a shadow radius outside the EHT-inferred interval. In this sense, the present EHT analysis provides an independent strong-field filter on the literature-motivated benchmark domains introduced in Sec.~\ref{sec:models}.

The M87$^*$ band is broad; at large charge the higher Keck lower bound is typically more restrictive than M87$^*$ and VLTI, as quantified below.


\subsection{EHT-Compatible Parameter Regions}
\label{subsec:eht_compatible_regions}

Applying Eq.~\eqref{eq:eht_allowed_region} shows that nontrivial bounds arise mainly at $Q/M=0.8$, with Keck generally most restrictive. Table~\ref{tab:EHT_parameter_constraints_new} summarizes these ranges.


\begin{table*}[htb]
\centering
\caption{EHT-compatible parameter ranges for the viable constant curvature branches of the selected $f(R)$ models. The quoted EHT bounds correspond to $Q/M=0.8$, where the
observational discrimination is strongest within the charge grid adopted in this work. In the M87$^{*}$/VLTI column, the first and second numerical values correspond to M87$^{*}$ and VLTI, respectively.}
\label{tab:EHT_parameter_constraints_new}

\begin{tabular}{|c|c|c|c|c|}
\hline
Model &
Parameter scan &
Theoretical viable domain &
M87$^{*}$/VLTI &
Sgr A$^{*}$--Keck
\\
\hline

A &
$\alpha$ &
$R_0=0,\;F'(R_0)=1$ &
No additional bound &
No additional bound
\\

B &
$b$ &
$1.6\le b\le12$ &
$1.6\le b\le12$ &
$1.6\le b\le12$
\\

C &
$\lambda$ ($n=2$) &
$\lambda\gtrsim0.94395$ &
$\lambda\gtrsim0.95324\,/\,0.95355$ &
$\lambda\gtrsim1.07227$
\\

C &
$n$ ($\lambda=1$) &
$n\gtrsim1.83560$ &
$n\gtrsim1.85762\,/\,1.85936$ &
$n\gtrsim2.18526$
\\

D &
$z_D$ &
$5.22422\le z_D\le8$ &
No additional bound &
No additional bound
\\

E &
$\lambda$ &
$\lambda\gtrsim0.90501$ &
$\lambda\gtrsim0.94838\,/\,0.94946$ &
$\lambda\gtrsim1.09907$
\\

F &
$\beta$ &
$\beta>1$ &
$\beta\gtrsim1.31384\,/\,1.31689$ &
$\beta\gtrsim1.70293$
\\

\hline
\end{tabular}
\end{table*}


The theoretical viable domains listed in the third column refer to the underlying constant-curvature branch conditions independently of the charge. For a given $Q/M$, the additional subextremal black hole condition discussed in Sec.~\ref{sec:model_independent_optical} is imposed separately when extracting the physical EHT-compatible region.


\subsection{Model-by-model comparison with EHT observations}
\label{subsec:eht_model_comparison}

\begin{figure}[!tbp]
\centering
\includegraphics[width=0.98\textwidth]{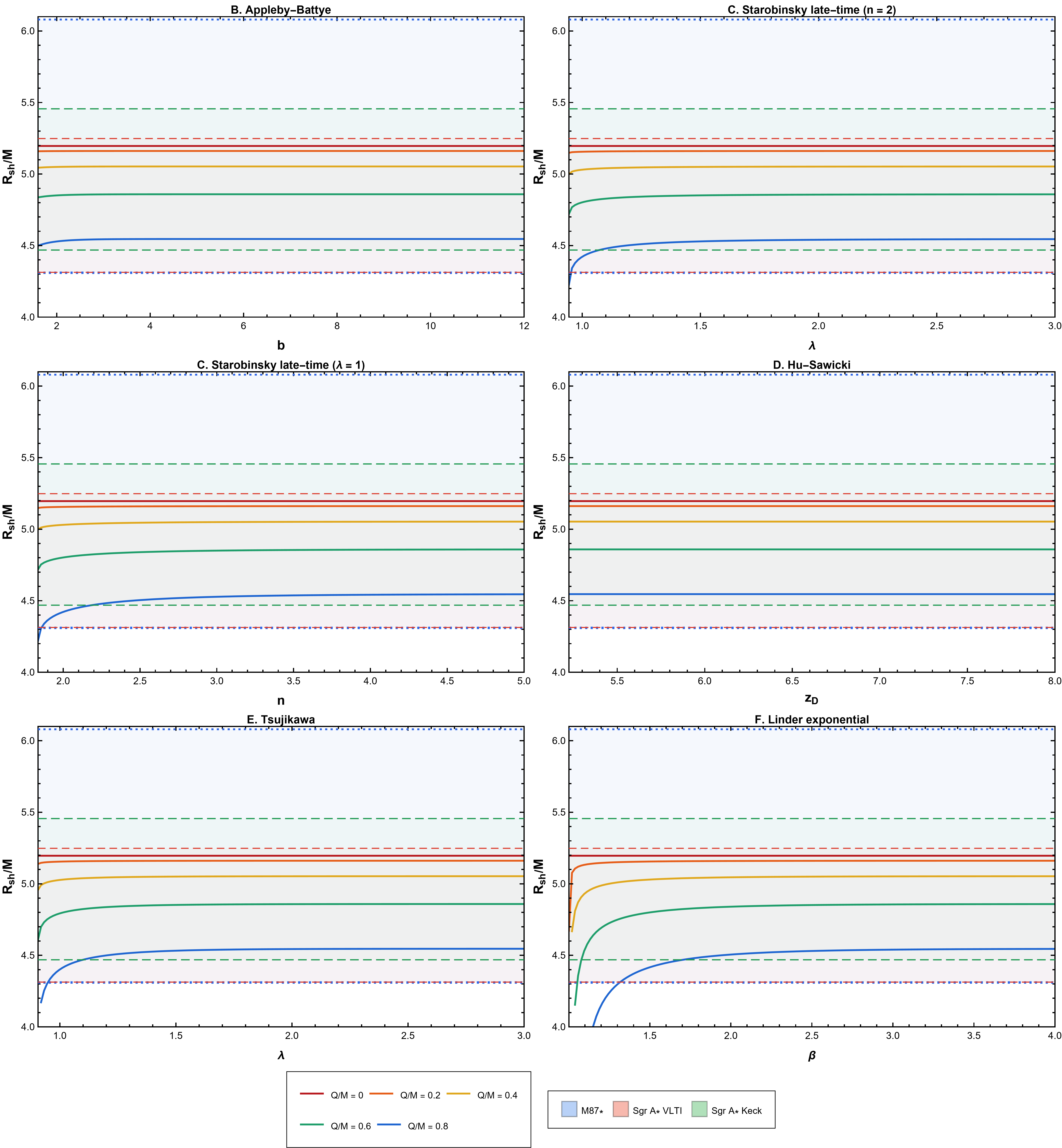}
\caption{\small
Shadow radius $R_{\rm sh}/M$ as a function of the selected model parameters for the viable constant curvature branches of Models B--F.
The five curves correspond to $Q/M=0,\,0.2,\,0.4,\,0.6,$ and $0.8$.
The shaded regions and dashed horizontal boundaries indicate the EHT-inferred shadow-size intervals for M87$^{*}$, Sgr~A$^{*}$--VLTI, and Sgr~A$^{*}$--Keck.
The six panels correspond, respectively, to the parameter scans in $b$ for the Appleby--Battye model, $\lambda$ and $n$ for the Starobinsky late-time model, $z_D$ for the Hu--Sawicki model, $\lambda$ for the Tsujikawa model, and $\beta$ for the Linder exponential model.
}
\label{fig:eht_parameter_constraints}
\end{figure}

Figure~\ref{fig:eht_parameter_constraints} shows the dependence of the shadow radius on the selected model parameters for the five charge values $Q/M=0,\,0.2,\,0.4,\,0.6,$ and $0.8$. The EHT-inferred intervals for M87$^{*}$, Sgr~A$^{*}$--VLTI, and Sgr~A$^{*}$--Keck are shown simultaneously, allowing the three observational constraints to be compared directly within the same parameter scans.


For \textbf{Model B} (Appleby--Battye Gravity), the predicted shadow radius depends only weakly on the parameter $b$ over the displayed interval $1.6\leq b\leq12$. For all charge values considered here, the
complete displayed range remains compatible with the M87$^{*}$, VLTI, and Keck intervals. Increasing $b$ drives $F'(R_0)$ closer to its GR-like value and produces only a small variation in $R_{\rm sh}$.
Therefore, within the parameter domain considered in this work, the present EHT shadow-size measurements do not provide an additional restriction on $b$ beyond the adopted theoretical viability range.

For \textbf{Model C} (Starobinsky Late-Time Model)
~\cite{Starobinsky:2007hu,PerezRomero:2017}, both $\lambda$ and $n$ produce a visible dependence of the shadow radius on the selected constant curvature branch. For the scan in $\lambda$ with $n=2$, the
full displayed interval remains compatible with all three observational bounds for $Q/M\leq0.6$. At $Q/M=0.8$, the lower observational bound becomes relevant, giving approximately $\lambda\gtrsim0.95324$ from M87$^{*}$,
$\lambda\gtrsim0.95355$ from VLTI, and
$\lambda\gtrsim1.07227$ from Keck.
A similar behavior is found when varying $n$ with $\lambda=1$.
For $Q/M\leq0.6$, the full displayed range remains compatible, whereas at $Q/M=0.8$ the corresponding lower bounds become $n\gtrsim1.85762$, $1.85936$, and $2.18526$ for M87$^{*}$, VLTI, and Keck, respectively.
Thus, for this model, observational discrimination becomes appreciable mainly in the largest-charge case considered here, with the Keck interval providing the strongest restriction.

For \textbf{Model D} (Hu--Sawicki Gravity), we characterize the constant curvature branch by
\begin{equation}
z_D=-\log_{10}\!\left[1-F'(R_0)\right].
\end{equation}
Over the displayed interval $5.22422\leq z_D\leq8$, the predicted shadow radius varies only very weakly. Consequently, the complete displayed range remains compatible with M87$^{*}$, VLTI, and Keck for all charge values considered. This weak sensitivity reflects the fact that $F'(R_0)$ remains very close to unity throughout the scan, so that the effective charge contribution $Q^2/F'(R_0)$ differs only slightly from the Reissner--Nordstr\"om value. The present EHT measurements therefore do not impose a stronger bound on $z_D$ within the range considered here.

For \textbf{Model E} (Tsujikawa Gravity), the shadow radius increases with $\lambda$ along the selected stable positive-curvature branch and gradually approaches a nearly constant value at larger $\lambda$.

For $Q/M=0.8$, the extremal black hole boundary occurs near $\lambda\simeq0.9081$. Therefore, only the very low-$\lambda$ portion of the corresponding curve below this value lies outside the subextremal black hole domain and is not used in extracting the
physical EHT-compatible bounds.

For $Q/M\leq0.6$, the full displayed parameter interval remains compatible with all three observational bands. At $Q/M=0.8$, however, the low-$\lambda$ part of the physical branch predicts a shadow radius below the observational lower limits. The corresponding approximate bounds are $\lambda\gtrsim0.94838$ from M87$^{*}$,
$\lambda\gtrsim0.94946$ from VLTI, and $\lambda\gtrsim1.09907$ from Keck. Hence, within the physical subextremal branch, the observational restriction becomes relevant only in the highest charge case considered here, with Keck again providing the strongest constraint.

Finally, for \textbf{Model F} (Linder Exponential Gravity) \cite{Linder:2009jz}, the dependence on $\beta$ is more pronounced, particularly near the lower end of the displayed parameter range. For $Q/M=0$ and $0.2$, the full displayed range remains compatible with all three observational intervals. At $Q/M=0.4$, the numerical branch displayed in the scan begins at $\beta\simeq1.01974$, which already lies above the corresponding extremal value $\beta_{\rm ext}\simeq1.0049$; therefore, this value
should not be interpreted as an independent lower bound imposed by the EHT data. For $Q/M=0.6$ and $0.8$, the subextremal boundaries occur near $\beta\simeq1.0310$ and $1.1494$, respectively. Only parameter values above the corresponding extremal boundary are interpreted as physical black hole configurations.

For $Q/M=0.6$, the approximate EHT-compatible lower bounds are $\beta\gtrsim1.05294$ from M87$^{*}$, $\beta\gtrsim1.05320$ from VLTI, and $\beta\gtrsim1.07780$ from Keck. The strongest restrictions occur at $Q/M=0.8$, for which the corresponding lower bounds become $\beta\gtrsim1.31384$, $\beta\gtrsim1.31689$, and $\beta\gtrsim1.70293$ for M87$^{*}$, VLTI, and Keck, respectively. Among the parameter scans considered here, the exponential model therefore exhibits one of the clearest charge-dependent changes in the EHT-compatible parameter domain.

Overall, the EHT comparison shows that the charged constant curvature $F(R)$ models considered here remain broadly compatible with the observational shadow-size intervals over significant parts of the displayed parameter domains. For small and moderate values of $Q/M$, most of the scanned ranges satisfy the M87$^{*}$, VLTI, and Keck bounds.
As the charge increases, however, the predicted shadow radius decreases and the lower observational limits become increasingly important.
Consequently, nontrivial parameter constraints appear mainly in the large-charge regime, particularly at $Q/M=0.8$. In these cases, the higher lower bound of the Keck interval makes it more restrictive than the corresponding M87$^{*}$ and VLTI bounds for several parameter scans.
In the effective optical language of Sec.~\ref{sec:model_independent_optical}, this behavior is controlled primarily by the combination $Q_{\rm eff}^2/M^2=Q^2/[F'(R_0)M^2]$ in the local quasi-asymptotically flat regime used for the numerical comparison.
The resulting bounds should therefore be interpreted as strong-field optical constraints complementary to, rather than replacements for, cosmological, Solar-System, and weak-field tests.

\FloatBarrier


\section{Summary and Conclusion}
\label{sec:conclusion}

In this work we investigated the optical properties of charged, static, constant-curvature black holes in six four-dimensional metric $F(R)$ gravity models and compared the results with EHT-inferred shadow-size intervals for M87$^*$ and Sgr~A$^*$. Rather than treating each gravitational action as an unrelated optical problem, we separated the common geometry of the charged solution from the model-dependent map to the constant curvature $R_0$ and derivative $F'(R_0)$.

A central outcome is that the charged metric is controlled by $Q_{\rm eff}^2=Q^2/F'(R_0)$ together with $R_0$. The photon-sphere condition eliminates the explicit $R_0$ dependence, while the photon-sphere radius retains its dependence on the effective charge. The finite-distance shadow radius depends additionally on the redshift factor and hence on the background curvature and observer position. These results make clear why distinct $F(R)$ functions can be optically degenerate when their effective parameters are equal or sufficiently close. The quadratic model provides a Reissner--Nordstr\"om optical reference branch in the constant-curvature sector considered here.

For the benchmark branches, the shadow is circular by spherical symmetry, and its size decreases monotonically as the physical charge is increased. At fixed nonzero $Q/M$ the model ordering follows the relative values of $F'(R_0)$, with the Tsujikawa benchmark producing the largest effective-charge correction and thus the smallest shadow. The quadratic and Hu--Sawicki results are nearly degenerate in the adopted parameter domain, while the intermediate model predictions are more clearly separated only at larger charge.

The observational comparison yields two complementary sets of results. First, all six fixed benchmark branches satisfy the adopted M87$^*$ and Sgr~A$^*$--VLTI shadow intervals over the displayed charge grid, whereas the Sgr~A$^*$--Keck interval excludes the chosen Starobinsky late-time and Tsujikawa benchmark points at $Q/M=0.8$. Second, parameter scans on locally stable, horizon-admissible branches reveal stronger restrictions in the high-charge sector. Because increasing $Q/M$ lowers the predicted shadow radius, the observational lower limits dominate the exclusions. The higher Keck lower bound is accordingly most restrictive in several scans.

The parameter scans show weak sensitivity to Appleby--Battye $b$ and Hu--Sawicki $z_D$. At $Q/M=0.8$, the Keck lower limits are $\lambda\gtrsim1.07227$ and $n\gtrsim2.18526$ for Starobinsky late-time gravity, $\lambda\gtrsim1.09907$ for Tsujikawa, and $\beta\gtrsim1.70293$ for Linder; complete intervals appear in the tables.

These bounds should be understood as constraints on the optical properties of specific charged constant-curvature backgrounds, not as unique determinations of an underlying $F(R)$ action. In particular, the adopted high-charge benchmarks explore geometrical sensitivity and should not be interpreted as measurements of the net electric charge of M87$^*$ or Sgr~A$^*$. The EHT comparison is performed in a controlled local quasi-asymptotically flat regime, while the general finite-distance formula remains necessary when curvature corrections at the observer position are non-negligible. The analysis also neglects rotation, emission physics, accretion structure and plasma effects that influence realistic horizon-scale images.

Future work could combine these finite-distance optical observables with rotating geometries, gravitational lensing, quasinormal spectra \cite{Suvorov:2019}, and more realistic EHT image modeling. Such complementary measurements are likely to be essential for breaking the optical degeneracy between different $F(R)$ functions and obtaining tighter strong-field constraints.


\FloatBarrier

\bibliography{sn-bibliography}

\end{document}